\documentclass[11pt]{scrartcl}
\usepackage[a4paper, textwidth=15cm, top=2.5cm, bottom=3.5cm, footskip=2cm]{geometry}
\usepackage{changepage}
\usepackage[T1]{fontenc}
\usepackage{graphicx}
\usepackage{amsmath}
\usepackage{mathtools}
\usepackage{newpxtext}
\usepackage{newpxmath}
\usepackage{multirow}
\usepackage{siunitx}
\usepackage{authblk}
\usepackage[hidelinks]{hyperref}
\usepackage[backend=biber, style=numeric-comp, sorting=none, giveninits=true,
    maxbibnames=6, minbibnames=1, isbn=false, eprint=false]{biblatex}
\DeclareNameAlias{default}{family-given}

\renewbibmacro{in:}{}
\DeclareFieldFormat[article,inbook,incollection,inproceedings,thesis,unpublished]{title}{#1\isdot}
\DeclareFieldFormat{journaltitle}{\mkbibemph{#1}}
\DeclareFieldFormat[article]{volume}{\mkbibbold{#1}}
\DeclareFieldFormat{pages}{#1}
\DeclareBibliographyDriver{article}{%
  \usebibmacro{bibindex}%
  \usebibmacro{begentry}%
  \usebibmacro{author/translator+others}%
  \setunit{\printdelim{nametitledelim}}\newblock
  \usebibmacro{title}%
  \newunit\newblock
  \usebibmacro{journal}%
  \setunit{\addspace}%
  \printfield{volume}%
  \setunit{\addcomma\space}%
  \printfield{pages}%
  \setunit{\addspace}%
  \printtext[parens]{\usebibmacro{date}}%
  \newunit\newblock
  \usebibmacro{doi+eprint+url}%
  \newunit\newblock
  \usebibmacro{addendum+pubstate}%
  \usebibmacro{finentry}}
\usepackage{nameref}

\newlength{\figwidth}
\let\origfigure\figure \let\endorigfigure\endfigure
\renewenvironment{figure}[1][tbp]{%
    \origfigure[#1]\begin{adjustwidth}{\dimexpr(\textwidth-\figwidth)/2\relax}{\dimexpr(\textwidth-\figwidth)/2\relax}}%
    {\end{adjustwidth}\endorigfigure}

\DeclareSIUnit\byte{B}
\newcommand{\dd}{\operatorname{d\!}{}}

\AtBeginDocument{\renewcommand*{\figurename}{Fig.}}  % KOMA resets \figurename at begin of document
\setkomafont{captionlabel}{\bfseries}

\setcapindent{0pt}
\setcapmargin{\dimexpr(\textwidth-\figwidth)/2\relax}

\title{Exploiting partial separability for scalable multivariate optimization of proton therapy plans}
\author[1,2]{Maximilian J. Hofer}
\author[1,2,$\dagger$]{Antony J. Lomax}
\author[1,*]{Ye Zhang}
\affil[1]{Center for Proton Therapy, Paul Scherrer Institute, Switzerland}
\affil[2]{Department of Physics, ETH Zurich, Switzerland}
\affil[*]{Corresponding author: ye.zhang@psi.ch}
\affil[$\dagger$]{Present address: RaySearch Laboratories AB, Stockholm, Sweden }

\date{}

\begin{document}
\maketitle

\begin{abstract}
Automatic differentiation enables gradient-based optimization in numerous disciplines. However, due to unfavourable memory scaling of reverse-mode differentiation, high-dimensional problems involving physical simulations remain challenging. A pertinent example is treatment planning for proton radiotherapy via pencil-beam scanning, where standard practice is limited to the linear subproblem of beam-intensity modulation. Here we present a systematic approach to multivariate optimization that also incorporates pencil-beam positions, energies, and beam angles. Leveraging the partially separable structure arising from the additivity of pencil-beam doses, we compute gradients in parallel using dual numbers and accumulate them directly, without storing a large Jacobian. Memory usage is therefore effectively independent of the number of pencil beams and uncertainty scenarios. Furthermore, we use dual numbers to construct gradient-enhanced polynomial chaos expansions aimed at more sample-efficient robust optimization. Applied to eight brain-tumour cases, multivariate optimization consistently achieves less overdosing and better robustness for plans with few pencil beams than intensity-only optimization.
\end{abstract}

\section{Introduction}\label{sec:intro}
\begin{figure}[thbp!]
    \centering
    \includegraphics[width=\linewidth]{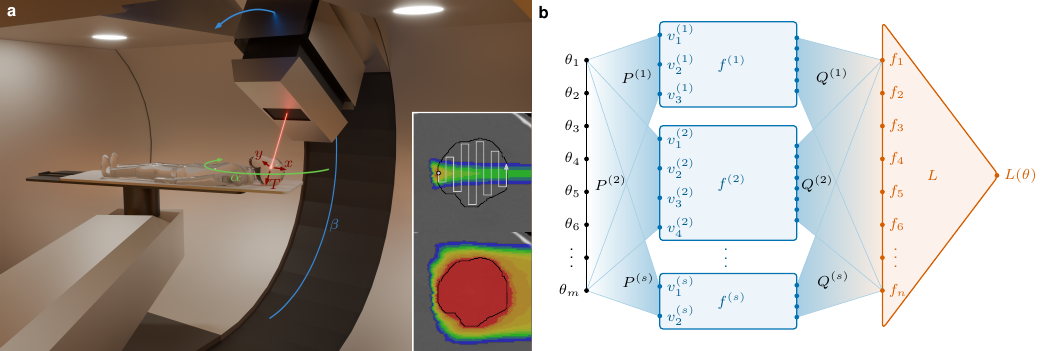}
    \caption{\textbf{Setting and problem structure.} \textbf{a}, Illustration of a cancer irradiation with protons. Numerous narrow pencil beams (glowing red) are individually modulated and sequentially delivered to accumulate a conformal dose distribution (inset, top: one pencil beam with symbolic scanning trajectory; bottom: cumulative dose from superposition). Our method offers a way of jointly optimizing all dynamically controllable parameters, which are the couch and gantry angles $(\alpha,\beta)$ of each field, together with intensity, kinetic energy $T$, and lateral displacement $(x,y)$ of each pencil beam. \textbf{b}, Visualization of an optimization problem with partially separable substructure. Each $f^{(k)}$ only depends on a low-dimensional projection $v^{(k)}\coloneqq P^{(k)}\theta$ of the input state $\theta\in\mathbb{R}^m$. This enables memory-efficient, parallel use of forward-mode automatic differentiation (AD) for the bulk (blue) of the computational graph, while only resorting to adjoint AD for the often cheap cost function $L$. Proton therapy exhibits this structure, as the total dose is the sum of contributions from individual pencil beams, each depending on only a few parameters.}
    \label{fig:overview}
\end{figure}

Scanned proton therapy~\cite{lomax1999intensity} is an advanced form of radiotherapy that magnetically steers thin \emph{pencil beams} of protons into cancer patients in order to destroy the tumorous tissue, as illustrated in Fig.~\ref{fig:overview}a.
By virtue of the \emph{Bragg peak} that historically motivated the use of protons in oncology~\cite{wilson1946radiological}, each pencil beam deposits most of its energy as absorbed \emph{dose} in a localized region (a \emph{spot}) of a few millimetres (depending on the material composition) whose depth can be controlled by adjusting the beam energy. By superimposing a large number ($\sim 10^3$--$10^6$) of such pencil beams with individually modulated parameters, highly conformal dose distributions can be achieved. In current practice, however, only the fluences of pencil beams are typically optimized, whereas other controllable parameters such as beam angles and spot positions are chosen heuristically, despite extensive research on beam configuration optimization~\cite{cao2022reflections}. Incorporating these additional degrees of freedom into the optimization process could further improve plan quality, or compensate for additional constraints that might otherwise be too restrictive. For example, there is evidence that the use of optimized spot positions can substantially shorten treatment times~\cite{van2020shortening, lansonneur2024combined}. In view of these potential benefits, we believe that \emph{multivariate} optimization has not been explored more primarily due to the computational challenge in the traditional approach to treatment plan optimization.

To formulate the problem, let $m\in\mathbb{Z}^+$ denote the number of controllable parameters and $n\in\mathbb{Z}^+$ the number of points at which the distribution of delivered dose is evaluated. The optimization objective is then a composite function $L\circ f$, where $f:\mathbb{R}^m\to\mathbb{R}^n$ represents a dose calculation procedure and $L:\mathbb{R}^n\to\mathbb{R}$ is a loss function that encodes the treatment goals. In the univariate case (modulation of intensities only), $m$ is equal to the number $s\in\mathbb{Z}^+$ of pencil beams, and $f$ is linear, $f(\nu)=D\nu$, where $D\in\mathbb{R}^{n\times s}$ is the so-called \emph{dose influence matrix} and $\nu\in\mathbb{R}^s$ is the vector of beam intensities (e.g., in number of protons). Because radiation transport simulations are computationally expensive, $D$ is precomputed once, so that $f$ can be evaluated cheaply in each iteration, while the Jacobian $J_f(\nu)\equiv D$ comes for free. The problem with multivariate optimization is that $f$ becomes non-linear, so applying the same strategy would fail in two ways. First, the influence matrix becomes invalid after every update of the spot positions. Second, since the functional form of $f$ is no longer known analytically, computing the Jacobian efficiently is non-trivial. The main goal of this work is to present a solution to optimization problems of the same structure as those in scanned proton therapy, in a way that is scalable and naturally compatible with multivariate optimization and parallelization.

Our approach circumvents the first problem by omitting the computation of an influence matrix, similarly to the recently proposed \emph{beamlet-free optimization} (BFO) paradigm~\cite{pross2024beamlet, pross2025scalable}. By alternating between sampling Monte Carlo trajectories and updating spot weights, BFO accumulates dose directly on the final grid, thus avoiding the need to precompute $D$ altogether, which drastically reduces memory usage. In its current form, however, it is limited to univariate optimization and tied to a specific dose algorithm (Monte Carlo~\cite{souris2016fast}) and optimization scheme (stochastic coordinate descent~\cite{nesterov2012efficiency}). We see our approach as a generalization of BFO that overcomes these restrictions and is more suitable for parallelization.

The second challenge is overcome by noticing that we do not need the Jacobian of $f$ itself, but only the gradient of the composite loss $L\circ f$. This gradient can be obtained by automatic differentiation~\cite{griewank2008evaluating} (AD), a set of techniques for efficiently computing exact derivatives of arbitrarily complex functions, as long as they are built from elementary operations (see \nameref{sec:methods}). Arguably, its most prominent application is `backpropagation' in machine learning~\cite{rumelhart1986learning, baydin2018automatic}, a special case of \emph{reverse-mode} or \emph{adjoint} AD. This class of algorithms is the default choice for optimization problems, as these typically involve a single output as a result of many inputs. It has recently been applied in radiotherapy~\cite{simko2025physics, arsini2026differentiable}. However, as adjoint AD requires storing intermediate values across the entire computational graph, its memory scaling is poor for highly parallel simulations, such as those common in radiotherapy planning. We therefore employ \emph{forward-mode} AD, which directly accumulates derivatives during the forward pass and hence does not suffer from this issue. Furthermore, implementing it via \emph{dual numbers}, which essentially are truncated Taylor expansions (see \nameref{sec:methods}), is arguably simpler and less intrusive than recording a computational graph.

Although forward-mode AD is often unsuitable for high-dimensional optimization, we show that the additivity of pencil-beam dose allows it to be applied in a scalable and parallelizable way.
This property generalizes beyond proton therapy and can be leveraged with any composite objective $L\circ f$ for which $f:\mathbb{R}^m\to\mathbb{R}^n$ is \emph{partially separable}, in the sense that $s$ matrices $P^{(k)}\in\mathbb{R}^{p_k\times m}$, $Q^{(k)}\in\mathbb{R}^{n\times q_k}$, and functions $f^{(k)}:\mathbb{R}^{p_k}\to\mathbb{R}^{q_k}$ exist ($k=1,\dots,s$) such that for all $\theta\in\mathbb{R}^m$ (or in a subset thereof),
\begin{equation}\label{eq:separability}
f(\theta) = \sum_{k=1}^s Q^{(k)}f^{(k)}(P^{(k)}\theta)\,.
\end{equation}
For this decomposition to be useful, we further assume that the $p_k$ are significantly smaller than $m$, as indicated in the graphical representation in Fig.~\ref{fig:overview}b. Although partial separability of loss functions has been exploited for AD in optimization before~\cite{griewank1982partitioned, conn2013lancelot, schmidt2022tinyad}, our work differs in that it only assumes the \emph{substructure} $f$ to be partially separable, whereas $L$ has no structural constraint.

Our proposal furthermore generalizes to stochastic settings. This is relevant in proton therapy, as its high precision makes it particularly sensitive to deviations between planning and delivery~\cite{unkelbach2018robust, sterpin2024robustness}. We therefore demonstrate how (\emph{nested}) dual numbers can propagate sensitivity information for uncertainty quantification, which supports both robustness analysis~\cite{albertini2011necessary} and robust optimization~\cite{unkelbach2009reducing}. Specifically, we model uncertainties using polynomial chaos expansions~\cite{xiu2002wiener} (PCE), a well-established technique in the context of intensity-modulated proton therapy~\cite{perko2016fast, oud2024fast} (IMPT) and beyond~\cite{sudret2008global}. In contrast to previous uses in IMPT, we leverage the computed derivative information to construct more sample-efficient \emph {gradient-enhanced} PCEs~\cite{peng2016polynomial}. Based on these, we derive bilinear quadrature rules~\cite{wong2016bilinear} (see \nameref{sec:methods}), which integrate the PCEs into the optimizer in an implicit fashion.

\section{Results}\label{sec:results}
\subsection{Direct gradient accumulation for partially separable problems}
Viewing the problem first in an abstract form as shown in Fig.~\ref{fig:overview}b promotes generality and elucidates the relevance of the problem structure.
Indeed, the partially separable substructure described by equation \eqref{eq:separability} naturally suggests a mixed-mode automatic differentiation (AD) scheme~\cite{griewank2003accumulating, griewank2008evaluating} for the composite objective $L\circ f$, using forward-mode AD for the low-dimensional maps $f^{(k)}$ and reverse-mode AD for the often cheap-to-evaluate loss function $L$.
The key insight is that these two modes can be connected without buffering the numerous and potentially high-dimensional intermediate states $f^{(k)}(P^{(k)}\theta)$. To see this, we compute the gradient of the composite loss,
\begin{align}\label{eq:gradchain}
\nabla(L\circ f)(\theta) &= \sum_{i=1}^n \frac{\partial L}{\partial f_i}(f(\theta))\nabla f_i(\theta)\notag\\
&=\sum_{i=1}^n\sum_{k=1}^s \frac{\partial L}{\partial f_i}(f(\theta))\sum_{j=1}^{q_k}Q^{(k)}_{ij}\nabla f^{(k)}_j(v^{(k)})P^{(k)}\,,
\end{align}
where the $v^{(k)}\coloneqq P^{(k)}\theta$ are $p_k$-dimensional input vectors after projection.

As explained in the \nameref{sec:methods}, if the $p_k$ are small and the $f^{(k)}$ are differentiable at $v^{(k)}$, the gradients $\nabla f^{(k)}_j(v^{(k)})$ can be determined together with the function values $f^{(k)}_j(v^{(k)})$ in a single evaluation pass with dual numbers (or, if possible, analytically).
Rather than storing the intermediate states $f^{(k)}(v^{(k)})$, let alone the Jacobian $J_f$, equation \eqref{eq:gradchain} allows for direct accumulation of the individual contributions under the condition that the gradient $\nabla L(f(\theta))$ (with respect to $f$) is available. This can be achieved by a preceding calculation of $f(\theta)$, together with an application of adjoint AD to the loss function $L$ (which can even be omitted if $\nabla L$ is known analytically, as is the case in this study).

Having described the essence of the approach, which we will henceforth refer to as \emph{direct gradient accumulation} (DGA), we can readily identify two important theoretical properties.
First, the algorithm requires two forward passes through $f$: one to evaluate $\nabla L$ and one to evaluate and add up the component gradients $\nabla f^{(k)}$. The runtime complexity can therefore be expected to be similar to that of reverse-mode AD, where a backward and a forward pass are needed, as long as the $p_k$ are small. However, the memory complexity is considerably lower, as neither intermediate nor final states in the evaluation of $\nabla f^{(k)}$ need to be stored.
Second, DGA is compatible with a variety of parallelization patterns thanks to the numerous sums in equation \eqref{eq:gradchain}. Arguably, the most straightforward option is to dedicate separate threads to each element of some partition (potentially given by the $s$ projections $P^{(k)}$) of the $m$ components of the gradient vector, as this trivially ensures thread safety. That said, other choices might be superior for a given problem, especially if there are sparsity patterns that can be exploited (cf. \nameref{sec:methods}).

\subsection{Direct gradient accumulation in proton therapy}
In order to apply the presented formalism to proton therapy planning, we have developed a dedicated dose calculation engine in C\texttt{++}20 offering full support for dual numbers, as well as a Python optimizer that can interface with it. Thanks to platform-independent hardware acceleration with Kokkos~\cite{KokkosCore2022} (version 5), our implementation demonstrates compatibility of the proposed method with parallel architectures. All simulations shown in the following were run on a single Nvidia RTX 4090 graphics card.

We demonstrate our framework on eight brain-tumour cases previously treated at our institute with IMPT, labelled P1--P8. For consistency and clarity, we use the same loss function $L$ for each run (one exception below), comprising four soft constraints that are mathematically defined in the \nameref{sec:methods}.
In particular, a minimum and a maximum dose objective push the tumour dose towards a clinically prescribed dose $D_\text{ref}$, while a maximum dose--volume histogram (DVH) objective is applied to the brainstem, with the aim of keeping the 98\textsuperscript{th} dose percentile below $D_\text{ref}$.
Additionally, we include a \SI{1}{cm} ring structure around the tumour whose mean dose should be below $70\%D_\text{ref}$. This is computationally cheaper than simulating on all the healthy tissue, but still prevents the multivariate optimizer from pushing dose beyond the tumour (e.g., to favour homogeneity and tumour coverage).
The loss $L$ has units of dose and roughly corresponds to the mean deviation of a voxel dose from the objectives.
The ring mean and maximum tumour dose are equally weighted, while tumour underdosing and brainstem constraint violations are penalized 10 and 100 times more, respectively.

\begin{figure}[thbp!]
    \centering
    \includegraphics[width=\linewidth]{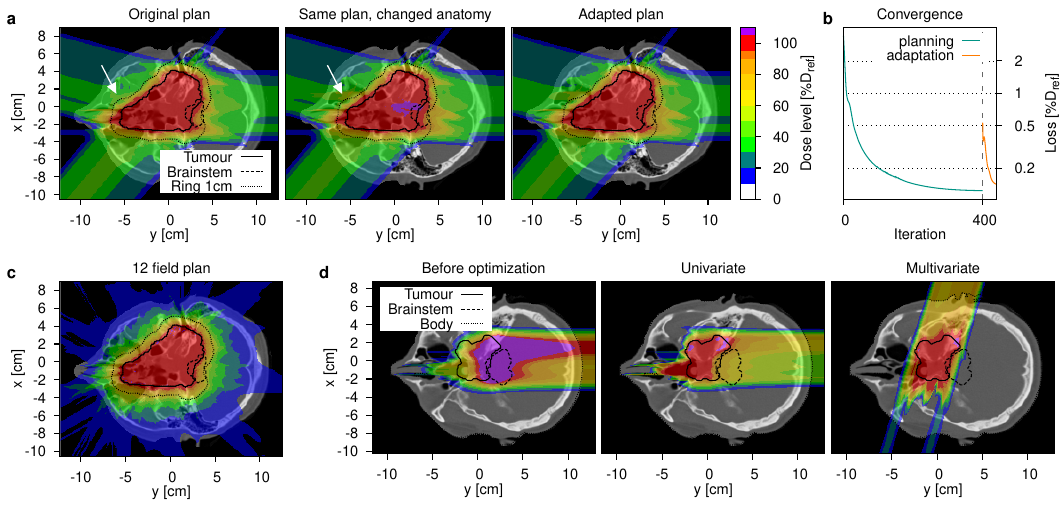}
    \caption{\textbf{Applications of direct gradient accumulation (DGA).} \textbf{a}, Left: An optimized plan for patient P1 where the left maxillary sinus (white arrows) is filled. Centre: Recalculating the same plan on a changed anatomy where the sinus is empty leads to a hot spot and more dose in the brainstem. Right: Instead of re-optimizing from scratch, DGA allows for cheap plan adaptations. \textbf{b}, Loss trajectory of the optimizations from \textbf{a}. Notice that the adaptation uses only a tenth of the iterations needed for the original optimization. \textbf{c}, Demonstration of scalability. After two minutes of optimizing 34,256 spot intensities across twelve fields, healthy tissue receives considerably less dose than in the three-field plan from \textbf{a} with 2,919 spots. Using DGA, the memory usage in both cases is essentially the same and orders of magnitude lower than with an influence matrix. \textbf{d}, Example of multivariate optimization on P2. Starting from a poor initial configuration (left), univariate optimization (centre) is confined to intensity modulation, while multivariate optimization (right) can additionally change spot positions and beam angles, finding a shorter path to the tumour while moving away from the brainstem.}
    \label{fig:capabilities}
\end{figure}

The key difference of our optimizer from conventional ones typically used in IMPT is the use of DGA (equation \eqref{eq:gradchain}) instead of storing a dose influence matrix. This can be beneficial in multiple ways that are demonstrated in Fig.~\ref{fig:capabilities}.

First, DGA is a natural choice for plan adaptation after geometric changes, as it requires only image preprocessing, but no precomputation of an influence matrix. An example is given in Fig.~\ref{fig:capabilities}a, where a plan was optimized on P1 modified with a filled-in left maxillary sinus. Over the treatment course, such a filling might disappear, compromising plan quality. This motivates \emph{daily adaptive proton therapy}~\cite{albertini2024first}, where the optimization geometry is updated on the treatment day. Using the traditional approach, even a small change in anatomy would in principle require recalculating the influence matrix and initial spot positions. In contrast, using DGA and dual numbers, our optimizer can proceed from the previous state with minimal overhead, repositioning spots on the way. The advantage of adaptation over full re-optimization is that only a fraction of the iterations are needed, as shown in Fig.~\ref{fig:capabilities}b.

Second, DGA's memory efficiency makes it highly scalable. The example in Fig.~\ref{fig:capabilities}c shows a plan with $s=\num{34256}$ spots across twelve \emph{fields} (groups of pencil beams with shared orientation), optimized for two minutes using intensity modulation only ($m=s$). The computation domain has CT resolution, but contains only the $n=\num{211612}$ voxels within the tumour, brainstem, and ring structure. Using many pencil beams reduces dose to healthy tissue, but also increases the computational burden (and delivery time). A naive implementation of a dose influence matrix would require $\SI{4}{\byte}\times n\times s=\SI{29}{\giga\byte}$ of memory in 32-bit precision. Although sparsity can be leveraged~\cite{lee2022moqui} to reduce the memory of the influence matrix by 1--2 orders of magnitude, it will still scale linearly with the scenario number in robust optimization (introduced below). Using DGA, only two dose grids restricted to the computation domain need to be stored instead, amounting to $\SI{4}{\byte}\times 2n=\SI{1.7}{\mega\byte}$, which is independent not only of $s$ but also of the number of scenarios, as those are computed sequentially.

Third, DGA is compatible with multivariate optimization, which is qualitatively demonstrated for P2 in Fig.~\ref{fig:capabilities}d. To encourage a large beam angle change, we deviate here from our standard loss function by removing the ring structure and adding mean dose penalties on both the brainstem and the full body mask (making $n=\num{2377750}$). The figure shows 1,000 iterations each of univariate and multivariate optimization, starting from the same initial configuration. The univariate run ($m=s=\num{1780}$) took \SI{181}{s}. The multivariate run optimizing intensities, lateral spot shifts, energies, and the gantry angle ($m=4s+1=\num{7121}$) took \SI{291}{s}.

\subsection{Multivariate optimization of spot-reduced plans}
In this and the following subsection, we use DGA to optimize and compare plans with deliberately sparse distributions of spots. The question that originally motivated this study is whether the additional degrees of freedom make multivariate optimization more resistant to degradations in the quality of treatments using reduced spot numbers (compared to univariate optimization). This is significant in proton therapy as lower numbers of delivered spots could lead to substantial reductions in treatment delivery times~\cite{van2020shortening, lansonneur2024combined}.

Starting in the non-robust setting, we optimize plans for all eight patients in both multivariate and univariate runs. Each pair starts from the same two-field initial configuration using a rectangular spot grid of \SI{8}{\milli\meter} lateral spacing and \SI{6}{MeV} energy spacing (which is sparse compared to our in-house clinical defaults of \SI{4}{mm} and \SIrange{1}{3}{MeV}). Multivariate runs use dual numbers to optimize the lateral spot offsets, the mean kinetic energy, and the gantry and couch angles. Intensities are optimized simultaneously, but notably without occupying a separate gradient component of the dual numbers, as the corresponding dose derivatives are trivial.

\begin{figure}[thbp!]
    \centering
    \includegraphics[width=\linewidth]{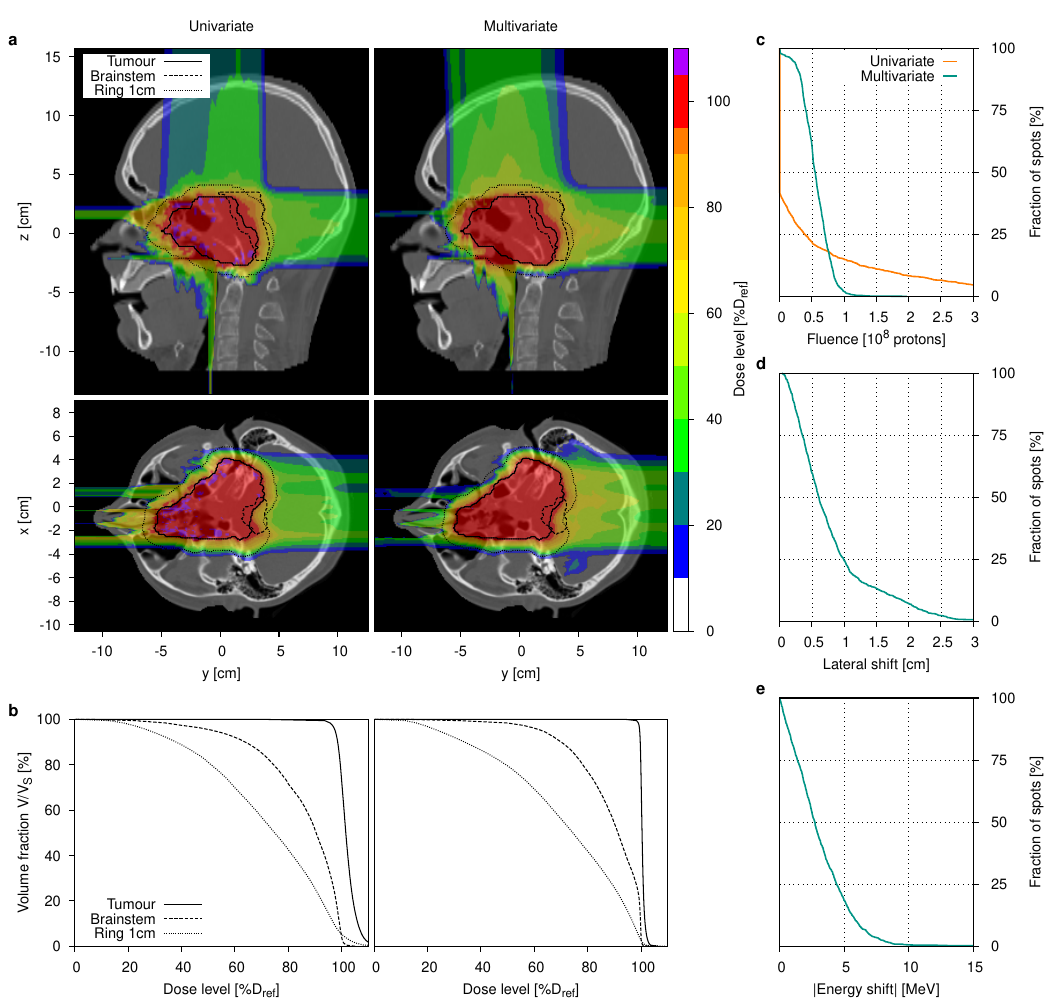}
    \caption{\textbf{Example optimizations with sparse spot placement. a}, Sagittal and axial slices of one univariate (left) and one multivariate (right) optimization for the same brain-tumour case (P1) and two-field configuration. Notice that the purple `hot spots', which indicate overdosing, are only seen after univariate optimization. \textbf{b}, (Cumulative) Dose-volume histograms (DVH). The DVH of the tumour after multivariate optimization comes closer to the ideal (a step function at the reference dose $D_\text{ref}$) than the univariate one. \textbf{c}, Cumulative spot-intensity distribution indicating the fraction of pencil beams with a given intensity (in number of protons) \emph{or more}. Univariate optimization spans a wider range of values, but effectively uses less than half of the available spots. \textbf{d--e}, Lateral and energy changes of the pencil beams after multivariate optimization. About 25\% and 18\% of spots are shifted by more than \SI{1}{cm} or \SI{5}{MeV}, respectively (in beam's-eye view, not considering the beam angle changes, which stayed below $5^\circ$ for these runs).}
    \label{fig:dosedvh}
\end{figure}

The plans for P1 are shown in Fig.~\ref{fig:dosedvh}a; the same plots for P2--P8 are provided as Extended Data Figs.~1--7. In all cases, multivariate optimization leads to less overdosing and steeper tumour DVH curves (Fig.~\ref{fig:dosedvh}b). Moreover, the cumulative fluence distribution (each point on the curve of which represents the fraction of spots with that fluence or more) in Fig.~\ref{fig:dosedvh}c shows that univariate optimization pushes most spots to the minimum intensity, whereas multivariate runs make a more democratic use of the available spots. Fig.~\ref{fig:dosedvh}d--e show the lateral and energy changes resulting from multivariate optimization.

\begin{figure}[thbp!]
    \centering
    \includegraphics[width=\linewidth]{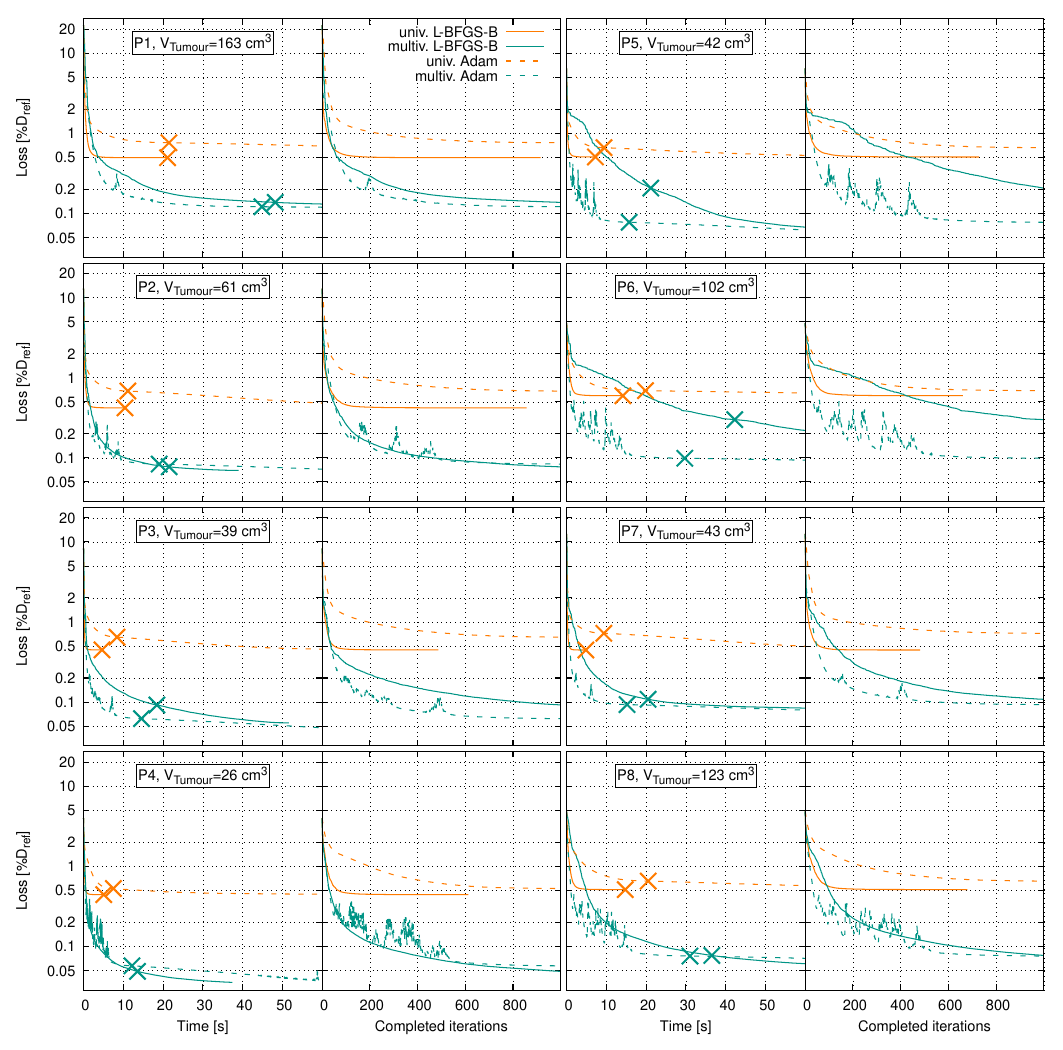}
    \caption{\textbf{Optimization trajectories.} For eight patient cases, the loss progression for univariate and multivariate non-robust optimization runs are compared both as a function of time and as a function of iteration number, using L-BFGS-B and Adam. Adam runs for at least 1,000 iterations and \SI{60}{\second}, while L-BFGS-B stops early if it does not improve further. Notice that single L-BFGS-B iterations may invoke multiple dose and gradient calculations. The crosses show when 1,000 iterations or premature convergence have been reached. Univariate optimization times might be further reduced by precomputing an influence matrix (at considerable memory cost), but this would not change the final loss or the convergence with iteration number.}
    \label{fig:convergence}
\end{figure}

Since the use of dual numbers increases the computational cost per simulation and may alter the convergence rate, we also study the optimization progression. Fig.~\ref{fig:convergence} shows the loss as a function of time and iteration number for all eight patients for both univariate and multivariate runs, once using L-BFGS-B~\cite{zhu1997algorithm} and once using Adam~\cite{kingma2015adam}. Adam uses standard parameters with a cosine learning rate schedule from 100\% to 5\% of the initial rate to dampen the noise at low cost values, and simple truncation to ensure box constraints.
Although a single iteration of L-BFGS-B can involve multiple dose calculations, it consistently converges faster than Adam for univariate runs. For multivariate runs, Adam performs as well, and for larger tumours even better.

\subsection{Robust optimization}
Because proton therapy is subject to uncertainties in simulation and delivery, the final loss values in Fig.~\ref{fig:convergence} must be seen as overfitting to the nominal scenarios. To model systematic uncertainties, we extend the dose calculation model to $f(\theta,\Xi)$, where the new argument $\Xi$ is a real random vector that parametrizes uncertainty scenarios and takes values in $\mathbb{R}^\mu$ for some $\mu\in\mathbb{Z}^+$. Optimization then minimizes the robust loss function in equation \eqref{eq:robloss} that we motivate in the \nameref{sec:methods}. All runs use a constant robustness weight of $r=0.6745$, which corresponds to optimizing the 75\textsuperscript{th} percentile of the random loss $L\circ f(\theta,\Xi)$ under the assumption of a log-normal distribution.

For concreteness, we focus on systematic uncertainties in positioning and stopping power estimation (cf. \nameref{sec:methods}), and assume that $\Xi=(\Delta x, \Delta y, \Delta z, \Delta S / S)$ is an uncorrelated, centred Gaussian vector with standard deviations $(\SI{3}{\milli\meter}, \SI{3}{\milli\meter}, \SI{3}{\milli\meter}, 3\%)$.

To evaluate equation \eqref{eq:robloss}, expectation and variance are computed analytically from (gradient-enhanced) polynomial chaos expansions (PCEs) on $\mathbb{R}^{\mu=4}$. We introduce labels of the form \texttt{(u/m)g<int>b<int>(l/s/d)} to distinguish different optimization configurations. The first letter in each code is either \texttt{'u'} for \textbf{u}nivariate or \texttt{'m'} for \textbf{m}ultivariate runs. The integer after the letter \texttt{'g'} indicates the number $g\in\{0,4\}$ of \textbf{g}radient components in the dual numbers used for uncertainty propagation (see next section). The number after \texttt{'b'} is the \textbf{b}atch size $b$, i.e., the number of scenarios sampled (with respect to $\Xi$) per optimization iteration used for estimating the robust loss function. The sampling strategy is described in the \nameref{sec:methods} and is by default deterministic (suffix \texttt{'d'}), but if the configuration code ends in \texttt{'s'}, the grid (transformed to standard normal coordinates) is randomly rotated with respect to the probability Haar measure on $SO(4)$ in each iteration to make the optimization \textbf{s}tochastic. When the \texttt{'s'} flag is set and $b=1$, the single scenario is instead directly sampled from the normal distribution that defines $\Xi$. For stochastic runs, an exponential moving average ($\text{EMA}^\text{(i+1)}=0.9\text{EMA}^{(i)}+0.1\theta^{(i+1)}$) of the state vector $\theta$ is returned rather than the last iterate. Since Adam is more suitable for stochastic optimization, we use it for consistency across all runs except for the univariate warm-up (suffix \texttt{'l'} for L-BFGS-B), as that ensured convergence in Fig.~\ref{fig:convergence}.

\begin{figure}[thbp!]
    \centering
    \includegraphics[width=\linewidth]{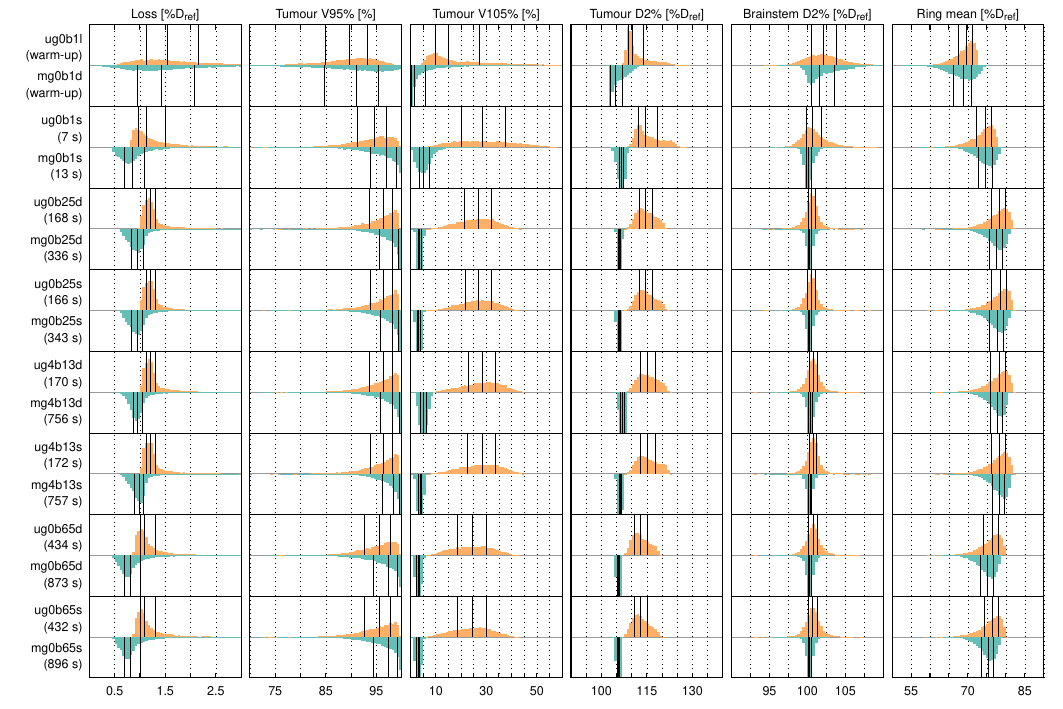}
    \caption{\textbf{Robust optimization schemes.} This figure compares the robustness of 16 optimization configurations (labels described in the main text) for patient P1. Each row contrasts a univariate run with a multivariate one (prefix \texttt{'u'} vs. \texttt{'m'}) that matches in all other parameters. Each plan was evaluated on $10^4$ randomly drawn scenarios, which are displayed as histograms of the loss and of relevant metrics. First, second, and third quartiles are indicated by black vertical lines. The first row shows the converged non-robust warm-ups. Other runs were given 300 iterations on top. Runtimes are shown in parentheses. The simplest multivariate stochastic run, \texttt{mg0b1s}, works strikingly well, given that it only considers one scenario per iteration and does not explicitly encourage robustness (as its variance approximation vanishes). The most complex run, \texttt{mg4b13s}, which uses nested dual numbers with $g=4$ gradient components and a batch size of $b=13$ scenarios, does not do better, despite leveraging the same amount of information as the runs with $b=65$ scenarios. The quartiles of \texttt{g4b13} runs lie closer to \texttt{g0b25} ones, which are shown for comparison.}
    \label{fig:robustness}
\end{figure}

Fig.~\ref{fig:robustness} compares the final plan robustness of 16 configurations.
The non-robust warm-ups (already shown in Fig.~\ref{fig:convergence}) serve as starting points and baseline: all univariate runs start from the univariate L-BFGS-B warm-up, and all multivariate runs from the multivariate Adam warm-up. Each run is given 300 iterations, which appeared sufficient for convergence in all cases, although this is difficult to judge for stochastic runs. An overview of the loss distributions for all patients is shown in Extended Data Fig.~8.

\subsection{The role of dual numbers in robustness analysis using PCE}
\begin{figure}[thbp!]
    \centering
    \includegraphics[width=\linewidth]{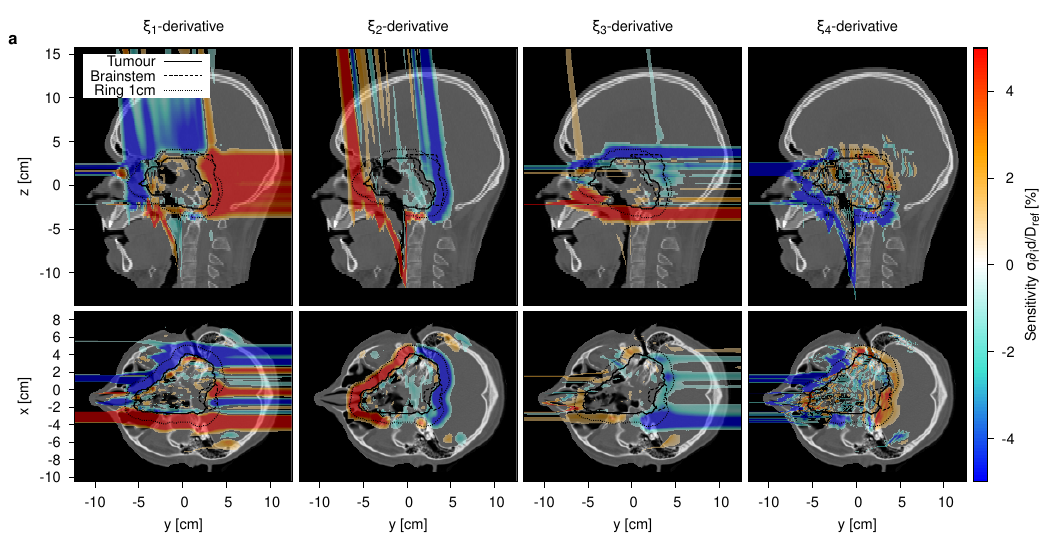}\\
    \includegraphics[width=\linewidth]{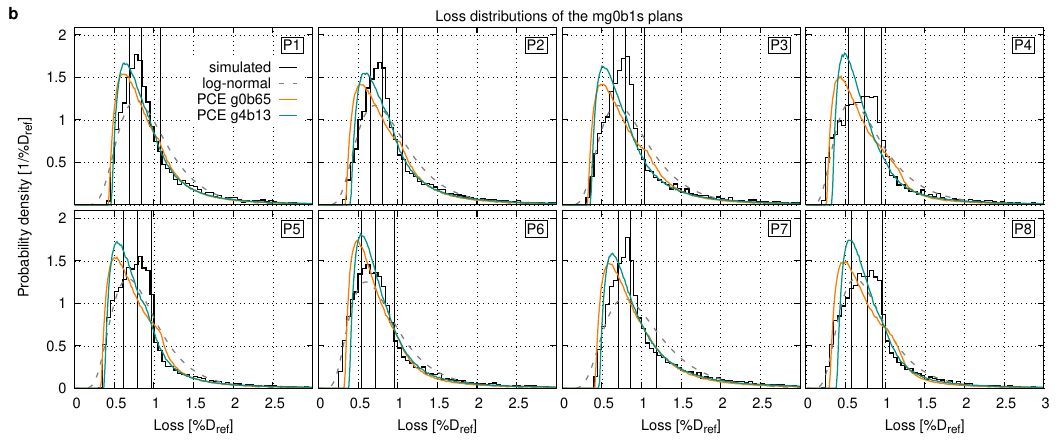}
    \caption{\textbf{Dual numbers in robustness analysis.} \textbf{a}, Dimensionless sensitivity maps. Shown are gradient components $\partial d/\partial \xi_i$, $i=1,2,3,4$ of a dose distribution calculated with dual numbers (\texttt{mg0b1s} plan on P1), scaled by the standard deviation $\sigma_i$ of each uncertainty parameter $\xi_i$, and by the reference dose $D_\text{ref}$. The first three uncertainty parameters $\xi_{1,2,3}=(\Delta x,\Delta y,\Delta z)$ are systematic patient shifts along each spatial axis. The fourth component $\xi_4=\Delta S/S$ denotes a systematic relative increase of stopping power in the patient, modelling the uncertainty when inferring this quantity from CT data. \textbf{b}, Probability distributions of the loss function $L\circ f(\theta,\Xi)$ estimated by polynomial chaos expansions (PCE). Gradient-enhanced PCEs built from 13 scenarios and ordinary ones built from the same amount of information (65 scenarios, but no derivatives) are compared to 60-bin histograms representing $10^4$ recalculations on randomly sampled scenarios. The black vertical lines show first, second, and third quartiles of the recalculated data. The dashed grey lines show log-normal distributions based on mean and variance of the logarithm of the recalculated losses.}
    \label{fig:pce}
\end{figure}

Instead of recalculating dose on $10^4$ random scenarios as in Fig.~\ref{fig:robustness}, plan robustness can also be evaluated with fewer samples using PCEs. In contrast to prior studies of PCE in proton therapy~\cite{perko2016fast, de2026probabilistic}, our framework can additionally propagate derivative information for each scenario. A single dose calculation with dual numbers provides enough information to construct a first-order Taylor expansion of the dose with respect to the uncertainty parameters $\Xi$. Thus, the gradient components give an inexpensive qualitative estimate of dose sensitivity (cf. Fig.~\ref{fig:pce}a).

Dual numbers improve sample efficiency when constructing higher-order PCEs, as detailed in the \nameref{sec:methods}. In our case ($g=\mu=4$), gradient-enhanced PCEs obtain five times the information per sample, but their construction typically takes less than five times longer. For example, a PCE with $b=13$ scenarios with $g=4$ gradient components per sample produces the same amount of information as an ordinary PCE using $b=65$ scenarios without gradients, but is on average 2.8 times faster during univariate optimization (compare \texttt{ug4b13d} to \texttt{ug0b65d} in Extended Data Fig.~\ref{fig:violin_all}). In multivariate optimization, this advantage is less pronounced, as the use of \emph{nested} dual numbers increases computational cost superlinearly.

Fig.~\ref{fig:pce}b demonstrates the use of PCEs for \texttt{mg0b1s} analysing loss robustness across all patients.

\section{Discussion}\label{sec:discussion}
Taking advantage of the partially separable substructure (Fig.~\ref{fig:overview}b) inherent to the optimization of proton therapy treatments, we have shown that direct gradient accumulation offers a memory-efficient and parallelizable alternative to conventional optimization based on precomputed influence matrices. Combined with forward-mode automatic differentiation via dual numbers, this provides a systematic approach to multivariate optimization. Properties of the resulting method include suitability for plan adaptation (Fig.~\ref{fig:capabilities}a--b), scalability with the number of beams (Fig.~\ref{fig:capabilities}c), and the ability to optimize field angles (Fig.~\ref{fig:capabilities}d).

One specific application that we have studied in more detail is the creation and analysis of proton therapy plans with sparse spot grids at a low computational cost. Previous studies reduced the spot number only \emph{a posteriori} by iteratively removing pencil beams from a conventional plan and re-optimizing~\cite{van2020shortening}, or were limited to shoot-through beams on dense spot grids~\cite{lansonneur2024combined}. In contrast, our framework starts the optimization directly from a sparse spot grid. In the eight patient cases we have studied, multivariate optimization consistently reached lower losses and better robustness than univariate optimization (see Fig.~\ref{fig:convergence} and Extended Data Fig.~\ref{fig:violin_all}).

Without a dose influence matrix, stochastic optimization becomes practical. This enables better coverage of the uncertainty space by randomly varying scenarios between iterations. Notably, the simplest stochastic multivariate configuration (\texttt{mg0b1s}), which involves only one randomly sampled scenario per iteration, yielded lower median losses than the corresponding deterministic runs with 25 scenarios per iteration (\texttt{mg0b25d}; see Extended Data Fig.~\ref{fig:violin_all}). Except for P7, the third quartiles are close as well, even though the former configuration does not actively penalize variance in the loss. It remains to be seen whether stochastic optimization offers sufficient robustness on more complex cases, but its fast runtimes make it at least attractive for uncertainty-aware warm-ups.

The use of (nested) dual numbers for uncertainty propagation via gradient-enhanced polynomial chaos expansions (PCEs) was also studied. The higher sample efficiency offers moderate speed-ups (Extended Data Fig.~\ref{fig:violin_all}), but the 75\textsuperscript{th} percentile of the loss was worse than for runs using ordinary PCEs with the same amount of information. Whether this will be problematic for more complex cases cannot be judged with our data. In either case, the derivative information supports quick robustness analysis (Fig.~\ref{fig:pce}).

As this feasibility study focuses on the computational foundations of our framework, the numerical results presented here are insufficient to assess clinical impact. A fair comparison with the clinical state of the art requires identical dose and optimization algorithms, which would in turn necessitate integrating our method into a mature treatment planning system. Because the framework is largely agnostic to both algorithms, such integration should be possible, although it could require substantial effort depending on the existing software architecture.

Future work will challenge the scalability of our framework by optimizing entire treatment courses, accounting for the temporal structure of delivery and anatomical changes. We are also extending the implementation with a Monte Carlo dose engine to investigate the influence of the statistical noise on the gradient accumulation and optimizer performance.

\section{Methods}\label{sec:methods}
\subsection{Automatic differentiation}
Automatic differentiation (AD) is a set of techniques for efficiently computing exact derivatives of arbitrarily complex functions that are built from elementary operations. In contrast to symbolic differentiation, AD directly computes numerical values rather than algebraic expressions, while, compared to numerical differentiation, it does not involve any approximations and is hence only limited by floating-point precision. Given $n+1$ positive integers $m_0,m_1,\dots,m_n$ and $n$ analytically known functions $f_k:\mathbb{R}^{m_{k-1}}\to\mathbb{R}^{m_k}$, $k=1,\dots,n$, the goal is to compute derivatives of the composite function $f\coloneqq f_n\circ f_{n-1}\circ\dots\circ f_1:\mathbb{R}^{m_0}\to\mathbb{R}^{m_n}$. To this end, we recursively define the intermediate function evaluations $y_0=x\in\mathbb{R}^{m_0}$ and $y_k=f_k(y_{k-1})\in\mathbb{R}^{m_k}$ for $k=1,\dots,n$. Denoting by $J_{f_k}(y)\in\mathbb{R}^{m_k\times m_{k-1}}$ the Jacobian of $f_k$ at $y\in\mathbb{R}^{m_{k-1}}$, the chain rule allows decomposing the Jacobian of $f$ at $x$ in terms of a matrix product,
\begin{equation}\label{eq:jacprod}
J_f(x) = J_{f_n}(y_{n-1})J_{f_{n-1}}(y_{n-2})\cdots J_{f_1}(y_0)\,.
\end{equation}
Rather than directly computing matrix--matrix products, which would require storing the individual Jacobians, it is more memory-efficient to only compute matrix--vector products, which can essentially be done in two ways.

In a single pass of \emph{forward-mode} AD, the directional derivative $\dd{f}_x(v_0)\equiv J_f(x)v_0$ along direction $v_0\in\mathbb{R}^{m_0}$ is evaluated by iteratively computing the matrix--vector products $v_k\coloneqq J_{f_k}(y_{k-1})v_{k-1}$ for $k=1,\dots, n$, i.e., traversing equation \eqref{eq:jacprod} from right to left. Notice that this follows the evaluation order of $f$, meaning that $y_k$ and $v_k$ can be evaluated simultaneously, knowing only $y_{k-1}$,
$v_{k-1}$, and $f_k$. Forward-mode AD is therefore very memory-efficient, but requires $m_0$ passes to obtain the full Jacobian, which tends to be slow for problems with many inputs.

In contrast, a single application of \emph{reverse-mode} or \emph{adjoint} AD computes a full gradient $\nabla(u^T_0f)(x)=u_0^TJ_f(x)$ of a one-dimensional projection in direction $u_0\in\mathbb{R}^{m_n}$. The vector--matrix products $u_k^T\coloneqq u_{k-1}^TJ_{f_{n-k+1}}(y_{n-k})$ are this time evaluated from left to right in equation \eqref{eq:jacprod}. This implies that the $y_k$ need to be precomputed in a forward pass before they can be used for \emph{gradient accumulation} in the backward pass. If $m_n\ll m_0$, the one forward and $m_n$ backward passes are usually much faster than the $m_0$ forward passes needed for forward-mode AD. However, precomputing the $y_k$ requires storage for $\sum_{k=0}^{n}m_k$ elements, while forward-mode AD needs memory for $\max_{k}2(m_k+m_{k-1})$ entries, which is usually independent of $n$.

In cases where both $n$ and $m_0$ are large, either mode scales poorly. However, the specific properties of the considered problem, presented in the main text and in Fig.~\ref{fig:overview}b, can be effectively exploited using a \emph{mixed-mode} approach. In particular, since the loss function $L$ in the outer layer of $L\circ f$ has only one output and is usually very simple, $\nabla L(f(\theta))$ is best computed using adjoint AD (or even manually). The partial separability of $f$ into functions $f^{(k)}$ with low-dimensional inputs, on the other hand, makes it possible to compute the components of $J_f(\theta)$ using the memory-friendly forward-mode AD. Instead of storing these components, they are directly accumulated according to equation \eqref{eq:gradchain}. A similar idea has been used before in differentiable rendering~\cite{vicini2021path}.

Having classified different approaches to AD, we will next describe the recommended way of implementing forward-mode AD using an established algebraic technique.
\subsection{Dual numbers}
Given a commutative ring $R$, we define the space of \emph{dual numbers with $m\in\mathbb{Z}^+$ gradient components} as the direct sum $\mathbb{D}_m(R) = R\oplus R^m$ equipped with standard addition and Leibniz's rule for multiplication,
\begin{subequations}\label{eq:dualalg}
\begin{align}
x_1\oplus g_1 + x_2\oplus g_2 &= (x_1+x_2)\oplus (g_1+g_2)\,,\label{eq:dualadd}\\
(x_1\oplus g_1)(x_2\oplus g_2) &= (x_1x_2)\oplus (x_1g_2 + g_1x_2)\,,\label{eq:dualmul}
\end{align}
\end{subequations}
for any $x_1,x_2\in R$ and $g_1,g_2\in R^m$. It is straightforward to check that these rules make $\mathbb{D}_m(R)$ a commutative ring with multiplicative identity $1\oplus 0$. Because the inclusion map $R\to\mathbb{D}_m(R):x\mapsto x\oplus 0$ is a homomorphism consistent with scalar multiplication on the direct sum viewed as a $(1+m)$-dimensional $R$-module, it is common to write $x$ instead of $x\oplus 0$. The resulting structure is that of a commutative algebra over $R$. As a free $R$-module, it is generated by the set $\{1, \varepsilon_1,\dots,\varepsilon_m\}$, where $\varepsilon_i = 0\oplus e_i$ and $e_i$ is the $i$-th standard basis vector of $R^m$. Every dual number $d\in\mathbb{D}_m(R)$ can hence be written uniquely as a linear combination $d = d_0+\sum_{i=1}^md_i\varepsilon_i$. The multiplication rule implies that $\varepsilon_i\varepsilon_j=0$ for all $i,j\in\{1,\dots,m\}$. An immediate consequence is that the $\varepsilon_i$ do not have multiplicative inverses, so $\mathbb{D}_m(R)$ can never be a field.

The generators $\varepsilon_i$ can be seen as infinitesimal perturbations. To understand this, let $f(X)\in R[\![X]\!]$ be a formal power series in $m$ variables $X=(X_1,\dots, X_m)$ with coefficients in $R$. The expression $f(X+\varepsilon)$ is then also a power series in $X$, although with coefficients in $\mathbb{D}_m(R)$. Its dual number components are revealed by performing a Taylor expansion around $X$,
\begin{equation}\label{eq:taylor}
f(X+\varepsilon) = \sum_{\alpha\in\mathbb{N}^m} \frac{\partial^\alpha f(X)}{\alpha!}\varepsilon^\alpha = f(X) + \sum_{i=1}^m \frac{\partial f(X)}{\partial X_i}\varepsilon_i\,,
\end{equation}
where $\alpha=(\alpha_1,\dots,\alpha_m)$ is a multi-index, $\alpha!\coloneqq\prod_{i=1}^m\alpha_i!$, $\partial^\alpha f(X)\coloneqq\frac{\partial^{|\alpha|}f}{\partial X_1^{\alpha_1}\cdots\partial X_m^{\alpha_m}}(X)$, and $\varepsilon^\alpha\coloneqq\prod_{i=1}^m\varepsilon_i^{\alpha_i}$. In the second step we used that $\varepsilon^\alpha=0$ whenever $|\alpha|\coloneqq\sum_{i=1}^m\alpha_i>1$, leading to a natural truncation of the Taylor series \emph{without} approximations.

\subsection{Automatic differentiation with dual numbers}
Equation \eqref{eq:taylor} shows that the gradient of a power series in $R$ can be determined by a single function evaluation in the larger space of dual numbers. For this to be practically useful, it is necessary to implement the algebraic rules of equation \eqref{eq:dualalg} for the most common elementary operations. Zero-cost abstractions in programming languages like C\texttt{++} or Rust make this very easy by allowing for custom data types that are made ergonomic by overloading of arithmetic operators and common mathematical functions. Any function written in terms of a generic floating-point type argument can then be evaluated with dual numbers. Thanks to its widespread use, it is not necessary to manually implement AD, as numerous libraries and bindings exist across different languages~\cite{revels2016forward, jax2018github, phipps2022automatic}. For optimal integration into our C\texttt{++} codebase, we nonetheless preferred a custom implementation.

Whichever approach is chosen, once the dual number algebra is available, the use of generics together with equation \eqref{eq:taylor} implies that the same implementation can be used to evaluate both the function and its derivatives---even simultaneously, which is why dual numbers fall into the category of forward-mode AD. Technically, within the terminology introduced previously, equation \eqref{eq:taylor} describes $m$ forward passes carried out at once. For small $m$, this can be more efficient than performing $m$ separate passes, as it allows for better vectorization and cache usage. However, for larger $m$, these advantages get undermined by the fact that computations on $\mathbb{D}_m(R)$ get increasingly expensive.

Another aspect of equation \eqref{eq:taylor} worth emphasizing is that the use of dual numbers is not intrusive, in the sense that no modification of the power series $f(X)$ needs to be made. It is only fed a different input. In practice, however, adding AD support to an existing codebase that was not designed for this purpose can be cumbersome. First, all hardcoded floating-point types have to be replaced with generic types, and appropriate overloads for basic mathematical operations have to be provided. Second, some functions might not be implemented in a differentiable way. For example, a function might rely on a discrete lookup table that is accessed by rounding a floating-point index. Such functions would need to be replaced, for instance, using linear interpolation. Third, the code might have external dependencies for which these changes cannot be made. The use of control flow statements such as \texttt{if} or \texttt{switch} can also be problematic, but often affects smoothness only in a negligible subset of the input space.

\subsection{Nested dual numbers}
The introduced formalism can be extended to compute higher-order derivatives by considering \emph{nested} dual number algebras, defined by the condition that the base ring $R$ is itself a dual number algebra, i.e., $R=\mathbb{D}_n(S)$ for some $n\in\mathbb{Z}^+$ and another ring $S$. If the algebraic rules of equation \eqref{eq:dualalg} are carefully implemented using a generic type for the components, these nested types can be constructed for free. To understand their use, we denote by $1,\varepsilon_1,\dots,\varepsilon_m\in\mathbb{D}_m(R)$ the generators of the outer algebra, by $1,\eta_1,\dots,\eta_n\in\mathbb{D}_n(S)$ those of the inner algebra, and we consider a power series $f(X,Y)\in S[\![X,Y]\!]$ in two sets of variables $X=(X_1,\dots,X_m)$ and $Y=(Y_1,\dots,Y_n)$. In analogy to equation \eqref{eq:taylor}, we first compute $f(X,Y+\eta)=f(X,Y)+\sum_{j=1}^n\partial_{Y_j}f(X,Y)\eta_j$ and observe that the result is again a power series in $X$, but now with coefficients in $R$. Thus, another application of equation \eqref{eq:taylor} yields
\begin{align}
f(X+\varepsilon,Y+\eta) = f(X,Y) &+ \sum_{i=1}^m\partial_{X_i}f(X,Y)\varepsilon_i + \sum_{j=1}^n\partial_{Y_j}f(X,Y)\eta_j \notag\\
&+ \sum_{i=1}^m\sum_{j=1}^n\partial_{X_i}\partial_{Y_j}f(X,Y)\varepsilon_i\eta_j\,.\label{eq:nestedtaylor}
\end{align}
Although our only use for nested dual numbers is covered by this formula for cross-derivatives, we mention that the full Hessian of a power series $g(X)\in S[\![X]\!]$ can also be obtained by setting $f(X,Y)=g(X+Y)$ and evaluating equation \eqref{eq:nestedtaylor} at $Y=0$. Even higher derivatives can be obtained by further nesting, but at an exponentially growing cost in the number of nesting levels.

\subsection{Radiotherapy treatment planning}
Having described the abstract machinery for computing derivatives, our attention shall now move back to radiotherapy. The goal of \emph{treatment planning} (with either photons or protons) is to optimize a dose distribution around a tumour in a cancer patient. The geometry is defined by a medical image usually obtained from a computed tomography (CT) scan that, by means of the stoichiometric method~\cite{schneider1996calibration}, is converted to physical properties such as the stopping power. Although not strictly necessary, we assume that dose calculations are performed at CT resolution and enumerate from 1 to $n$ the voxels of interest. A \emph{dose distribution} is then simply a vector in $\mathbb{R}^n_{\geq 0}$. It depends on a set of actively optimized parameters $\theta\in\mathbb{R}^m$ (cf. Fig.~\ref{fig:overview}a) that we call the \emph{dynamic state}, parameters that are known or even controllable but left fixed during optimization (which we omit from the notation), and parameters that are neither controllable nor accurately known, and should hence be treated probabilistically. For simplicity, we model these unknown parameters by a random vector $\Xi$ taking values in $\mathbb{R}^\mu$, where $\mu\in\mathbb{Z}^+$. A \emph{dose calculation algorithm} is then basically a mapping $f:\mathbb{R}^m\times\mathbb{R}^\mu\to\mathbb{R}^n_{\geq 0}$ that is partially separable as defined in equation \eqref{eq:separability} (for a fixed realization of $\Xi$). This property formalizes the fact that radiation treatments are based on the superposition of contributions by $s\in\mathbb{Z}^+$ independent sources (in this study proton pencil beams).

In practice, radiotherapy plans are not delivered at once, but split into (often more than 20) treatment sessions called \emph{fractions}. This improves the resistance of healthy tissues against the radiation, as they possess better repair mechanisms than cancerous cells. In this work, we only consider the optimization of a single fraction, which amounts to the assumption that the planning geometry remains fixed throughout the treatment and that all uncertainties are systematic, i.e., they affect all fractions in the same way. We expect our method to be extensible to account for random uncertainties, and inter- and intra-fractional geometry variations following existing techniques~\cite{fredriksson2021robust, dormal2026near}, but exploring this is left for future work.

\subsection{Dose calculation}
The transport of radiation is in general governed by the six-dimensional integro-differential linear Boltzmann transport equation~\cite{vassiliev2017monte, bedford2019calculation, kyprianou2026unified}. Although direct solution attempts (by discretization and solution of a sparse linear system) exist~\cite{bush2011dosimetric, bedford2023discrete}, they are considered memory-costly and overall not as far developed as alternatives, especially in proton therapy. Nevertheless, the mathematical formalism can be useful in deriving more practical approaches like Monte Carlo methods~\cite{agostinelli2003geant4, souris2016fast, vassiliev2017monte} and simplified deterministic algorithms~\cite{burlacu2024yet}. Of growing interest in recent years are deep learning approaches~\cite{pastor2022millisecond}, in which a black-box model is trained on reference dose distributions (usually from Monte Carlo simulations) to predict dose directly on the geometry without explicitly transporting radiation in a physical way.

For simplicity and performance, we opted for a heuristic, analytical \emph{ray-casting} method~\cite{schaffner1999dose} that was long in use at our institute. For a given source index $k\in\{1,\dots, s\}$, it estimates the dose in voxel $i\in\{1,\dots,n\}$ as
\begin{equation}\label{eq:raycasting}
\begin{split}
f^{(k)}_i((\nu_k,x_k,y_k,T_k), \xi)={}&\nu_k\frac{\mathrm{IDD}(T_k, \mathrm{WED}(i,\xi))}{2\pi\sigma_x\sigma_y}\\
&\times\exp\left(-\dfrac{(x_k-x(i,\xi))^2}{2\sigma_x^2} - \dfrac{(y_k-y(i,\xi))^2}{2\sigma_y^2}\right)\,,
\end{split}
\end{equation}
where $x_k,y_k,T_k,\nu_k\in\mathbb{R}$ are the lateral offsets, mean kinetic energy, and particle count of the considered pencil beam (cf. Fig.~\ref{fig:overview}a), respectively, while $x(i,\xi)$ and $y(i,\xi)$ are the offsets at the given voxel, $\mathrm{WED}(i,\xi)$ is the \emph{water-equivalent depth} at the centre of voxel $i$, $\mathrm{IDD}(T,z)$ is the \emph{integral depth--dose} curve (i.e., the dose deposited by a pencil beam of energy $T$ in water integrated over the transverse plane at depth $z$), and $\sigma_x=\sigma_x(T_k,\mathrm{WED}(i,\xi))$ and $\sigma_y=\sigma_y(T_k,\mathrm{WED}(i,\xi))$ describe the beam shape.

The uncertainty variables $\Xi_1,\Xi_2,\Xi_3\sim\mathcal{N}(0, (\SI{3}{\milli\meter})^2)$ were used to model independent, systematic shifts of the patient along the coordinate axes, while $\Xi_4\sim\mathcal{N}(0, (3\%)^2)$ models a systematic relative error in the estimation of water-equivalent depth, which is given by $\mathrm{WED}(i,\xi)=(1+\xi_4)\int_0^{z(i,\xi)} \mathrm{RSP}(x(i,\xi), y(i,\xi), \tilde{z})\dd\tilde{z}$. Here, $\mathrm{RSP}$ is the stopping power (relative to water), computed via Bethe's equation~\cite{bethe1930theorie}, and integrated along a ray through the voxel centre parallel to the beam axis. Omitted in equation \eqref{eq:raycasting} is the dependence on couch and gantry angles (implicitly contained in the use of beam's-eye view coordinates).

To ensure differentiability, the lookup tables of the depth--dose curves require interpolation. Because of the sharpness of the Bragg peak, our strategy is to first shift the curves by an energy-dependent amount to align the peaks, then apply bilinear interpolation across energy and depth, before finally shifting the result back.

Thanks to the simplicity of equation \eqref{eq:raycasting}, it is possible to compute the dose in all voxels independently and concurrently. This is particularly useful for restricting the dose calculation to a subset of voxels, which can significantly reduce runtime cost during optimization. By dedicating a thread to each voxel and summing the contributions of all sources within that thread, the algorithm becomes embarrassingly parallel for dose calculation. In contrast, as mentioned in the main text, the gradient accumulation in equation \eqref{eq:gradchain} would require parallelization across sources to inherently avoid data races. For simplicity, we used ray-casting also for that part, enhanced with atomics for thread safety. Profiling of the univariate warm-up runs indeed revealed overhead of a few milliseconds of the gradient accumulation compared to the dose calculation step, but this was not clearly attributable to the use of atomics.

It should be noted that ray-casting and other highly approximate methods achieve performance by sacrificing accuracy, which can be particularly problematic in lung tissue~\cite{taylor2017pencil}. However, another study~\cite{winterhalter2019evaluation} suggested that it can still be useful for optimization if followed by an accurate Monte Carlo method. The advantage of such a hybrid approach is that the unmatched speed of ray-casting allows for longer searches in the high-dimensional optimization space, while the quality of the result can still be judged based on a Monte Carlo recalculation.

It should be emphasized that our implementation is written in a modular way, such that the ray-casting engine could be easily replaced by another algorithm. The current limitation to this specific choice only has practical reasons, not fundamental ones. We expect our framework to be compatible with all the aforementioned kinds of dose algorithms, as long as they are implemented in a conforming way (composed of differentiable operations, using generics for the floating-point type, separating different source contributions, and interpolating discrete data where necessary).

\subsection{Metrics}
Once a dose distribution has been computed, it needs to be evaluated. This is commonly done on the basis of individual voxel structures that have been contoured by a physician during planning, including the tumour volume, as well as organs at risk (OARs). In our formalism, a structure $S$ is just a subset $S\subseteq\{1,\dots,n\}$ of voxel indices. Given a dose distribution $d\in\mathbb{R}^n$, many metrics can be derived from the generalized mean, in our domain often called the \emph{equivalent uniform dose}~\cite{niemierko1997reporting}, defined as
\begin{equation*}
\operatorname{EUD}_a(d,S)\coloneqq \sqrt[a]{\frac{1}{|S|}\sum_{i\in S} d_i^a}\,.
\end{equation*}
The real parameter $a\neq 0$ allows for a smooth transition between the minimum dose in the structure, $\min_{i\in S}d_i$ (in the limit $a\to -\infty$), the arithmetic mean $\operatorname{EUD}_1(d,S)$, and the maximum dose $\max_{i\in S}d_i$ (as $a\to\infty$).

The other important class of metrics is based on cumulative dose--volume histograms~\cite{drzymala1991dose} (DVH) such as those seen in Fig.~\ref{fig:dosedvh}b. Given a dose level $\hat d\in\mathbb{R}_{\geq 0}$ and a volume fraction $\hat v\in[0,1]$, the DVH curve can be characterized by either of the two functions
\begin{align*}
v(\hat d; d,S)&\coloneqq \frac{1}{|S|}\left|\left\{i\in S: d_i\geq \hat d\right\}\right|\,,\\
D(\hat v; d,S)&\coloneqq \inf\left\{\hat d \in\mathbb{R}_{\geq 0}: v(\hat d; d,S)\leq \hat v\right\}\,.
\end{align*}
For a given reference dose $D_\text{ref}\in\mathbb{R}_{\geq 0}$ (usually the tumour prescription), it is common to write, e.g., `$V95\%$' instead of `$v(0.95D_\text{ref}; d,S)$', or `$D2\%=105\%$' instead of `$D(0.02; d,S)=1.05D_\text{ref}$'. Important special cases of these metrics are the near-maximum dose $D2\%$, the median $D50\%$, and the near-minimum dose $D98\%$, which have the advantage of being more robust against outliers than the actual maximum, mean, and minimum dose. The metrics $V95\%$ and $V105\%$ are commonly used to quantify tumour coverage and overdosing.

\subsection{Loss functions}
As the above metrics were used for plan evaluation, it is natural to directly derive optimization objectives from them. We have implemented six kinds of dosimetric loss functions $\mathbb{R}^n\rightarrow \mathbb{R}_{\geq 0}$ taken from the literature~\cite{fredriksson2013robust}, each corresponding to a comparative statement about a metric that is imposed on a structure $S$. Minimizing the \emph{minimum} and \emph{maximum EUD} objectives given by
\begin{align*}
L_{\text{min-EUD},S,\hat d,a}(d)&\coloneqq\left(\hat d - \mathrm{EUD}_a(d,S)\right)_+\,,\\
L_{\text{max-EUD},S,\hat d,a}(d)&\coloneqq\left(\mathrm{EUD}_a(d,S)-\hat d\right)_+
\end{align*}
aims at satisfying the conditions $\mathrm{EUD}_a(d,S)\geq \hat d$ and $\mathrm{EUD}_a(d,S) \leq \hat d$, respectively. Here, $(x)_+=\max\{0,x\}$ for $x\in\mathbb{R}$. A \emph{minimum DVH} constraint can be written as $v(\hat d; d,S)\geq \hat v$, or equivalently $D(\hat v; d,S)\geq \hat d$. A \emph{maximum DVH} constraint looks the same, but with flipped inequality signs. Multiple implementations are possible, but given the requirement of differentiability, we found the (squared) objectives
\begin{align*}
L_{\text{min-DVH},S,\hat d,\hat v}(d)^2&\coloneqq \frac{1}{|S|}\sum_{i\in S}\Theta\left(d_i-D(\hat v;d,S)\right)\left(\hat d-d_i\right)_+^2\,,\\
L_{\text{max-DVH},S,\hat d,\hat v}(d)^2&\coloneqq \frac{1}{|S|}\sum_{i\in S}\Theta\left(D(\hat v;d,S)-d_i\right)\left(d_i-\hat d\right)_+^2
\end{align*}
to work particularly well, where $\Theta:\mathbb{R}\to\{0,1\}$ is the Heaviside function (with convention $\Theta(0)=1$). Finally, the \emph{minimum} and \emph{maximum dose} constraints $\min_{i\in S} d_i \geq \hat d$ and $\max_{i\in S} d_i\leq \hat d$ are implemented as
\begin{align*}
L_{\text{min-dose},S,\hat d}(d)^2&\coloneqq \frac{1}{|S|}\sum_{i\in S}\left(\hat d-d_i\right)_+^2\,,\\
L_{\text{max-dose},S,\hat d}(d)^2&\coloneqq \frac{1}{|S|}\sum_{i\in S}\left(d_i-\hat d\right)_+^2\,.
\end{align*}
Mathematically, these functions are equivalent to the special cases $L_{\text{min-DVH},S,\hat d,1}(d)^2$ and $L_{\text{max-DVH},S,\hat d,0}(d)^2$, respectively, but we have implemented them separately, partly for efficiency, but mainly to preserve the semantic distinction.

Given a set $C$ of constraints, where each $c\in C$ labels one of the above objectives $L_c$ (including type, structure, and parameters), we compute the overall loss function as a weighted quadratic mean,
\begin{equation*}
L(d) \coloneqq \sqrt{\sum_{c\in C} w_c L_c(d)^2}\,,
\end{equation*}
where $w_c\in (0,1]$ are user-defined weights normalized such that $\sum_{c\in C} w_c = 1$. This loss function can be interpreted as an average of missing/excess dose, where the use of a quadratic rather than arithmetic mean leads to disproportionately larger penalties for bigger violations. Since the loss function is known analytically, we have implemented the derivatives manually, although an application of reverse-mode AD, as suggested in the main text, would have been possible as well.

\subsection{Robust loss function}
Because the composite loss $L\circ f(\theta,\xi)$ depends on the random variable $\Xi$, the optimization problem is not well-defined until we specify a way of integrating out these auxiliary parameters to obtain a deterministic objective function $l:\mathbb{R}^m\to\mathbb{R}_{\geq 0}$.
Numerous choices exist and have been systematically reviewed~\cite{unkelbach2018robust}.
Most are based on a non-empty, finite subset $B\subseteq\mathbb{R}^\mu$ of scenarios and are defined by a generalized mean~\cite{taasti2020automated},
$l_{a,B}(\theta)\coloneqq\sqrt[a]{\sum_{\xi\in B}p_\xi L(f(\theta,\xi))^a}$,
where $p_\xi$ is a probability mass function on $B$ that could, e.g., be uniform or derived by conditioning on $\Xi\in B$.
The parameter $a\in\mathbb{R}_{>0}$ allows transitioning smoothly between arguably the most common approaches of \emph{expectation optimization}, $l_{1,B}(\theta)\approx\mathbb{E}[L(f(\theta,\Xi))]$, and \emph{worst-case optimization}, $\lim_{a\to\infty}l_{a,B}(\theta)=\max_{\xi\in B}L\circ f(\theta,\xi)$.

The problem with the latter is that what constitutes the worst case depends heavily on the choice of $B$. In particular, if the batch size $|B|$ is small, a critical part of the scenario space might be missed, while large $|B|$ may lead to unnecessarily conservative plans, sacrificing quality for unlikely scenarios. On the other hand, expectation optimization does not explicitly encourage robustness at all, in the sense that it does not penalize large variance of $L\circ f(\theta,\Xi)$. Although $l_{a,B}$ for $a>1$ balances these issues, the degree of conservativeness now depends on both $a$ and $B$ in a way that is difficult to quantify and interpret. Recent works have mitigated these challenges by only considering scenarios below a certain cost percentile~\cite{fredriksson2026percentile}, or by adding a variance-dependent penalty to the expectation of dose or cost~\cite{pross2025scalable, cristoforetti2025scenario, de2026probabilistic}.

Following the latter approach, a straightforward choice would be to optimize $\mathbb{E}[L\circ f(\theta,\Xi)]+r\sqrt{\mathrm{Var}[L\circ f(\theta, \Xi)]}$, where the parameter $r\geq 0$ allows tuning the degree of robustness. If $L\circ f(\theta,\Xi)$ were Gaussian, it would directly correspond to optimizing a specific quantile depending only on $r$. However, since the loss is known to be non-negative by construction, it should be assumed skewed towards larger values. We have therefore opted for a robust loss function based on a geometric mean with variance penalty,
\begin{equation}\label{eq:robloss}
l(\theta)\coloneqq D_\text{ref}\exp\left(\mathbb{E}\left[\log \frac{L\circ f(\theta, \Xi)}{D_\text{ref}}\right]+r\sqrt{\operatorname{Var}\left[\log\frac{L\circ f(\theta, \Xi)}{D_\text{ref}}\right]}\right)\;.
\end{equation}
Here, the interpretation of optimizing a specific quantile holds if $L\circ f(\theta,\Xi)$ is log-normally distributed (cf. Fig.~\ref{fig:pce}). In order to avoid problems due to diverging logarithms, we force $L$ to be strictly positive by imposing conflicting soft constraints on the tumour dose (a minimum and a maximum dose constraint for the same dose level forbid $L=0$ except in the practically impossible case of a perfectly homogeneous distribution). As in most related methods, we evaluate equation \eqref{eq:robloss} using a finite batch $B\subseteq\mathbb{R}^\mu$ of scenarios. However, the use of dual numbers allows observing not only the cost at a scenario $\xi$, but also its gradient $\nabla_\xi L\circ f(\theta,\xi)$ or parts of it. Summarizing all of this information in a vector $\lambda\in\mathbb{R}^{b(1+g)}$, where $b=|B|$ and $g\in\mathbb{Z}_{\geq 0}$ is the count of gradient components carried by the dual number ($g=0$ includes the case of not using dual numbers), we will show in the next subsection how to systematically construct quadrature rules $\mathbb{E}[\log L]\approx w^T\lambda$ and $\mathrm{Var}[\log L]\approx \lambda^T W\lambda$, for some weights $w$ and a matrix $W$. Especially in this step, working with logarithms is beneficial, as it ensures preservation of positivity after interpolation and exponentiation. Based on the quadrature rules, it becomes trivial to express the gradient $\nabla l(\theta)$ in terms of $\nabla_\theta L\circ f(\theta,\xi)$ and $\nabla_\theta\otimes\nabla_\xi L\circ f(\theta,\xi)$. The cross-derivatives can be computed using nested dual numbers, as described further above.

\subsection{Polynomial chaos with gradients}
In this subsection we briefly summarize the theory of gradient-enhanced polynomial chaos expansions needed to evaluate equation \eqref{eq:robloss} and show how derivative information can be leveraged within robustness analysis. For more generality we refer to the literature~\cite{peng2016polynomial, perko2016fast, wong2016bilinear}.

Given a random vector $\Xi$ with values in $\mathbb{R}^\mu$ as before, we consider the vector space $L^2(\mathbb{R}^\mu)$ of square-integrable functions $h:\mathbb{R}^\mu\to\mathbb{R}$ with inner product $\langle h_1,h_2\rangle\coloneqq\mathbb{E}[h_1(\Xi)h_2(\Xi)]$. We assume that the probability density function of $\Xi$ is known and falls off sufficiently fast such that for every $N\in\mathbb{Z}_{\geq 0}$, the vector space $V_N$ of polynomials of total degree at most $N$ in $\mu$ variables is contained in $L^2(\mathbb{R}^\mu)$. Let $\{\phi_j\}_{j=1}^{M_N}$ be an orthonormal basis of $V_N$, i.e., $\langle \phi_i, \phi_j \rangle = \delta_{ij}$ for all $i,j\leq M_N$, where $M_N=\binom{N+\mu}{\mu}$ is the dimension of $V_N$. Let $B\subseteq\mathbb{R}^\mu$ be a finite set of scenarios, $b\coloneqq|B|$, and let $\Lambda_g$ be a linear operator that maps a function $h\in L^2(\mathbb{R}^\mu)$ to \emph{observations}, i.e., to a vector $\Lambda_g h\in\mathbb{R}^{b(1+g)}$ that for each scenario contains one function evaluation and $g$ derivative evaluations (as obtained by evaluating the functions on $\mathbb{D}_g(\mathbb{R})$). We denote by $\Phi\coloneqq (\Lambda_g \phi_1,\dots, \Lambda_g \phi_{M_N})\in\mathbb{R}^{b(1+g)\times M_N}$ the \emph{design matrix} which contains the observations corresponding to basis polynomials.

For an unknown function $h\in L^2(\mathbb{R}^\mu)$ (such as $\log L\circ f(\theta,\cdot)$ in this study), our goal is to approximate $h$ using a polynomial $p=\sum_{j=1}^{M_N}c_j\phi_j$ of degree at most $N$. This can be done by minimizing the least-squares error $\|\Lambda_g h - \Lambda_g p\|^2=\|\Lambda_g h-\Phi c\|^2$ with formal solution $c\coloneqq(\Phi^T\Phi)^{-1}\Phi^T\Lambda_g h$. Writing $\lambda\coloneqq\Lambda_g h$ and $u\coloneqq \Lambda_g 1$ (observations on the constant one function), we can approximate $\mathbb{E}[h]\approx\mathbb{E}[p]=w^T\lambda$, $\mathbb{E}[h^2]\approx\mathbb{E}[p^2]=\lambda^T \tilde{W}\lambda$, and $\mathrm{Var}[h]\approx\mathrm{Var}[p]=\lambda^T W\lambda$, where $\tilde{W}\coloneqq\Phi(\Phi^T\Phi)^{-2}\Phi^T$, $w\coloneqq \tilde{W}u$, and $W\coloneqq \tilde{W}-ww^T$.
If the matrix inversion is well-defined, the bilinear quadrature rule $\langle h_1,h_2\rangle\approx (\Lambda_g h_1)^T\tilde{W}\Lambda_g h_2$ will be exact for $h_1,h_2\in V_N$.
Equivalently, exactness on $V_N$ means that $\Phi^T\tilde{W}\Phi=I_{M_N}$ is the $M_N\times M_N$ identity matrix.
A necessary condition for this is that the amount of observed data at least matches the basis size, $b(1+g)\geq M_N$.
For this to be sufficient, $\Lambda_g$ must be injective on $V_N$, meaning that $\Lambda_g h=0$ implies $h=0$ for all $h\in V_N$. For $g=0$, this is true for almost all choices of $B$. The Alexander--Hirschowitz theorem~\cite{hirschowitz1995polynomial, brambilla2008alexander} implies the same for $g=\mu$, except in the special cases where $N=2$ and $2\leq b\leq \mu$, or where $(\mu,N,b)\in\{(2,4,5),(3,4,9),(4,3,7),(4,4,14)\}$. We simply avoid these configurations in our study.

In our implementation, $g\in\{0,\mu=4\}$ and $b\in\mathbb{Z}^+$ are user-defined (but $b\notin\{3,4,7,14\}$ if $g=4$), and $N$ is chosen as the largest integer for which $b(1+g)\geq M_N$. The remaining freedom in selecting the scenario set $B$ is used to improve the moment estimation on $V_{N+1}$. To this end, let $\tilde{\Phi}\coloneqq (\Lambda_g \phi_{M_N+1},\dots, \Lambda_g \phi_{M_{N+1}})\in\mathbb{R}^{b(1+g)\times (M_{N+1}-M_N)}$ denote the evaluations of the missing basis polynomials, such that $(\Phi,\tilde{\Phi})$ is the design matrix corresponding to $V_{N+1}$. The error of the bilinear quadrature rule on $V_{N+1}$ can be expressed by the matrix
\begin{equation*}
E\coloneqq (\Phi,\tilde{\Phi})^T\tilde{W}(\Phi,\tilde{\Phi})-I_{M_{N+1}}=\begin{pmatrix}
0 & \Psi\\
\Psi^T & \Psi^T\Psi-I_{M_{N+1}-M_N}
\end{pmatrix}\,,
\end{equation*}
where $\Psi\coloneqq\Phi^T\tilde{W}\tilde{\Phi}=(\Phi^T\Phi)^{-1}\Phi^T\tilde{\Phi}\in\mathbb{R}^{M_N\times (M_{N+1}-M_N)}$. Given two coefficient vectors $v_1,v_2\in\mathbb{R}^{M_{N+1}}$, the (signed) error on the corresponding polynomials $h_1=\sum_{j=1}^{M_{N+1}}(v_1)_j\phi_j$ and $h_2=\sum_{j=1}^{M_{N+1}}(v_2)_j\phi_j$ can be expressed as $(\Lambda_g h_1)^T\tilde{W}\Lambda_g h_2-\langle h_1, h_2\rangle=v_1^TEv_2$. Denoting by $\sigma$ the canonical probability measure on the unit sphere in $\mathbb{R}^{M_{N+1}}$, a mean square error can be defined as
$\int_{\|v_1\|=1}\int_{\|v_2\|=1} (v_1^TEv_2)^2\dd \sigma(v_2)\dd \sigma(v_1)$, which by spherical symmetry must be proportional to $\operatorname{tr}(E^TE)=\operatorname{tr}((\Psi^T\Psi)^2+I_{M_{N+1}-M_N})$. This motivates the definition of the error metric $\beta_g(B)\coloneqq \operatorname{tr}((\Psi^T\Psi)^2)$, which can be used to distinguish different scenario sets $B$.
For this study, we have precomputed scenario sets by minimizing $\beta_g(B)$ over $B\subseteq\mathbb{R}^\mu$ satisfying $|B|=b$ starting from multiple random initial guesses, optimizing each with L-BFGS-B~\cite{zhu1997algorithm} with finite-difference gradients, and taking the best one.

\section*{Data availability}
This work involved clinical data from patient treatments at PSI. All patients consented to the use of their data for research. However, for privacy reasons, identity-revealing information about these patients, including 3D image data, cannot be published. Also, we are currently not allowed to share the internal beam model and lookup tables. Configuration files of our pipeline and non-sensitive output data of this study are provided in a Zenodo repository \cite{hofer2026exploiting}. To run the pipeline, comparable image and beam data would have to be added.

\section*{Code availability}
All code used to produce the numerical results presented here is provided in the study's Zenodo repository \cite{hofer2026exploiting}. This includes the newly developed \emph{differentiable, unified dose engine} (du/de, v0.13.1), which will be further extended and released as a standalone open-source project on GitHub in 2027. The link will be added to the Zenodo repository.

\printbibliography

\section*{Acknowledgements}
We thank the IT team of the Centre for Proton Therapy at the Paul Scherrer Institute (PSI) for maintaining the computational infrastructure. We thank Tommaso Merli for performing the first optimization experiments with an early version of the differentiable dose engine during his master's thesis. We thank Dr~Muheng Li for providing the patient imaging and structure data, Dr~Carla Winterhalter for directing us to the Gantry~2 beam model, and Dr~Gabriel Meier for sharing the measured lookup tables used for ray-casting.

\section*{Author contributions}
M.J.H.: conceptualization, data curation, formal analysis, investigation, methodology, software, validation, visualization, writing -- original draft, writing -- review \& editing. A.J.L.: conceptualization, resources, supervision, writing -- review \& editing.  Y.Z.: conceptualization, investigation, funding acquisition, project administration, resources, supervision, writing -- review \& editing.

\section*{Funding}
This project has received funding from the Swiss National Science Foundation (grant no. 212855).

\section*{Competing interests}
Since August 2026, A.J.L. is employed at RaySearch Laboratories AB. This company had no role in this study, and none of its products were used. The other authors declare no competing interests.

\clearpage
\renewcommand*{\figurename}{Extended Data Fig.}
\setcounter{figure}{0}
\begin{figure}
    \centering
    \includegraphics[width=\linewidth]{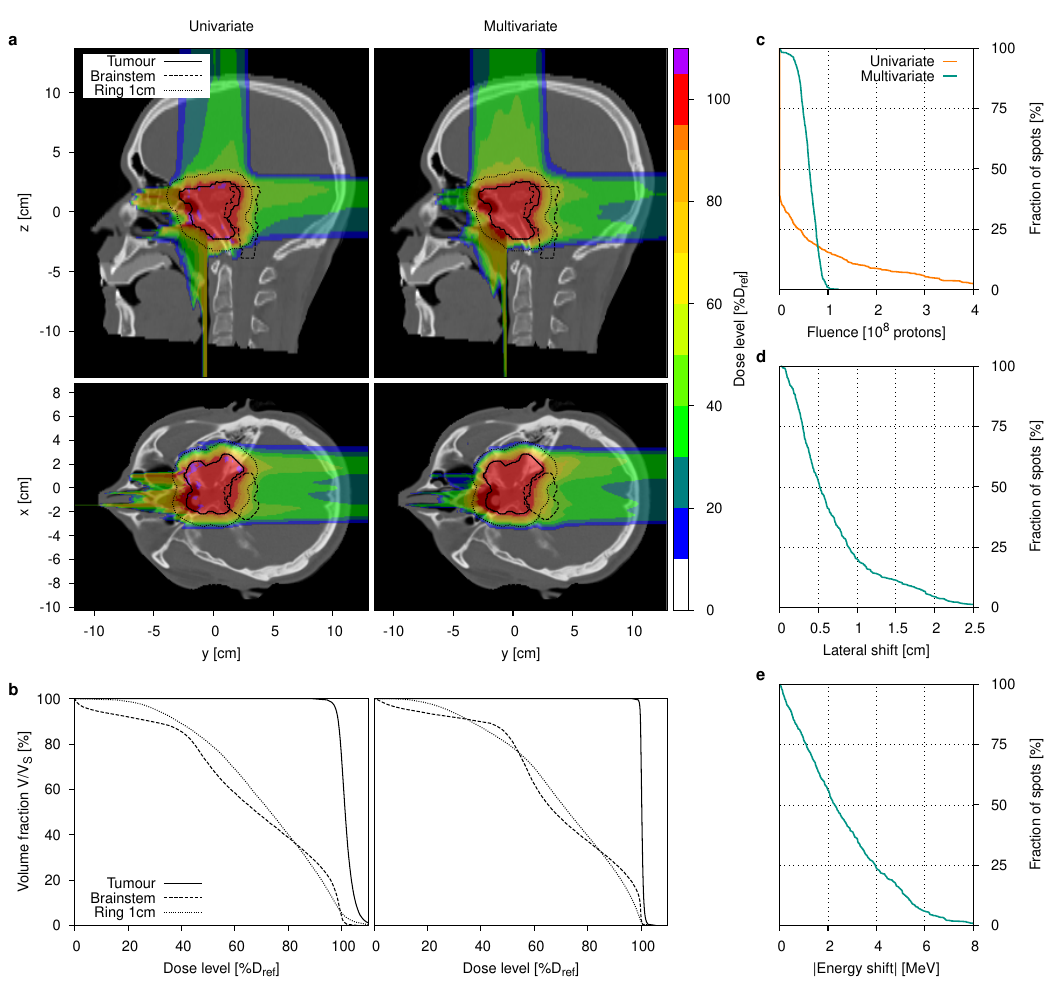}
    \caption{\textbf{Example optimizations with sparse spot placement for patient P2.} Same panels as in Fig.~\ref{fig:dosedvh}: \textbf{a}, dose slices; \textbf{b}, DVHs; \textbf{c}, spot-intensity distributions; \textbf{d--e}, lateral and energy shifts of the pencil beams after multivariate optimization.}
    \label{fig:spotreduced2}
\end{figure}
\begin{figure}
    \centering
    \includegraphics[width=\linewidth]{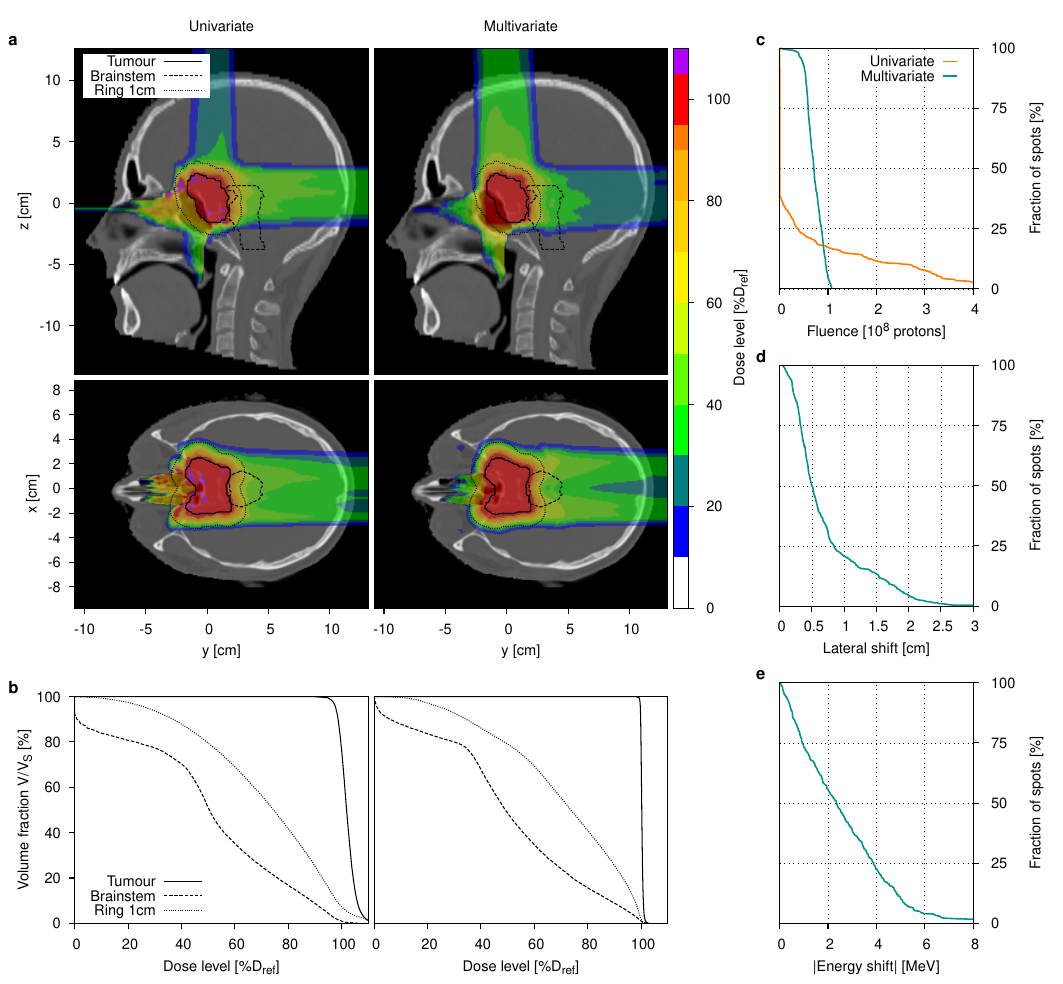}
    \caption{\textbf{Example optimizations with sparse spot placement for patient P3.} Same panels as in Fig.~\ref{fig:dosedvh}: \textbf{a}, dose slices; \textbf{b}, DVHs; \textbf{c}, spot-intensity distributions; \textbf{d--e}, lateral and energy shifts of the pencil beams after multivariate optimization.}
    \label{fig:spotreduced3}
\end{figure}
\begin{figure}
    \centering
    \includegraphics[width=\linewidth]{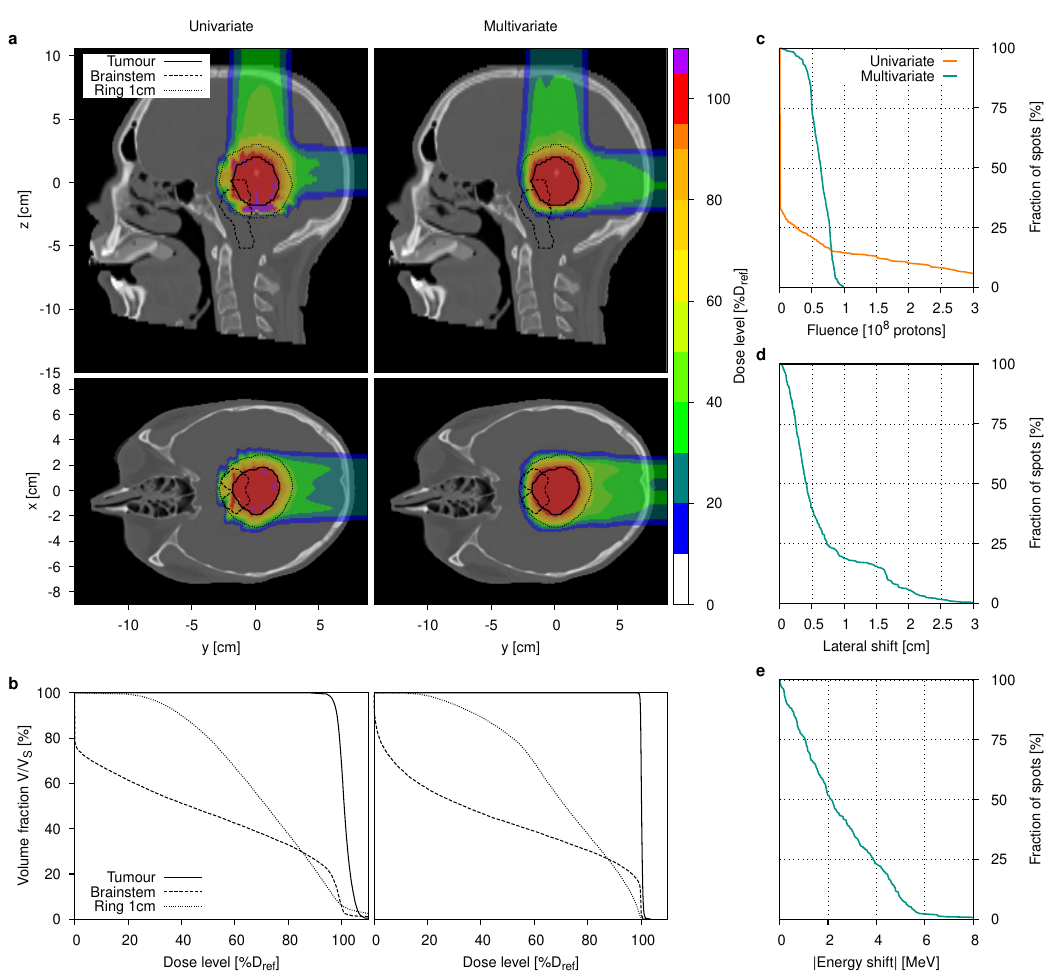}
    \caption{\textbf{Example optimizations with sparse spot placement for patient P4.} Same panels as in Fig.~\ref{fig:dosedvh}: \textbf{a}, dose slices; \textbf{b}, DVHs; \textbf{c}, spot-intensity distributions; \textbf{d--e}, lateral and energy shifts of the pencil beams after multivariate optimization.}
    \label{fig:spotreduced4}
\end{figure}
\begin{figure}
    \centering
    \includegraphics[width=\linewidth]{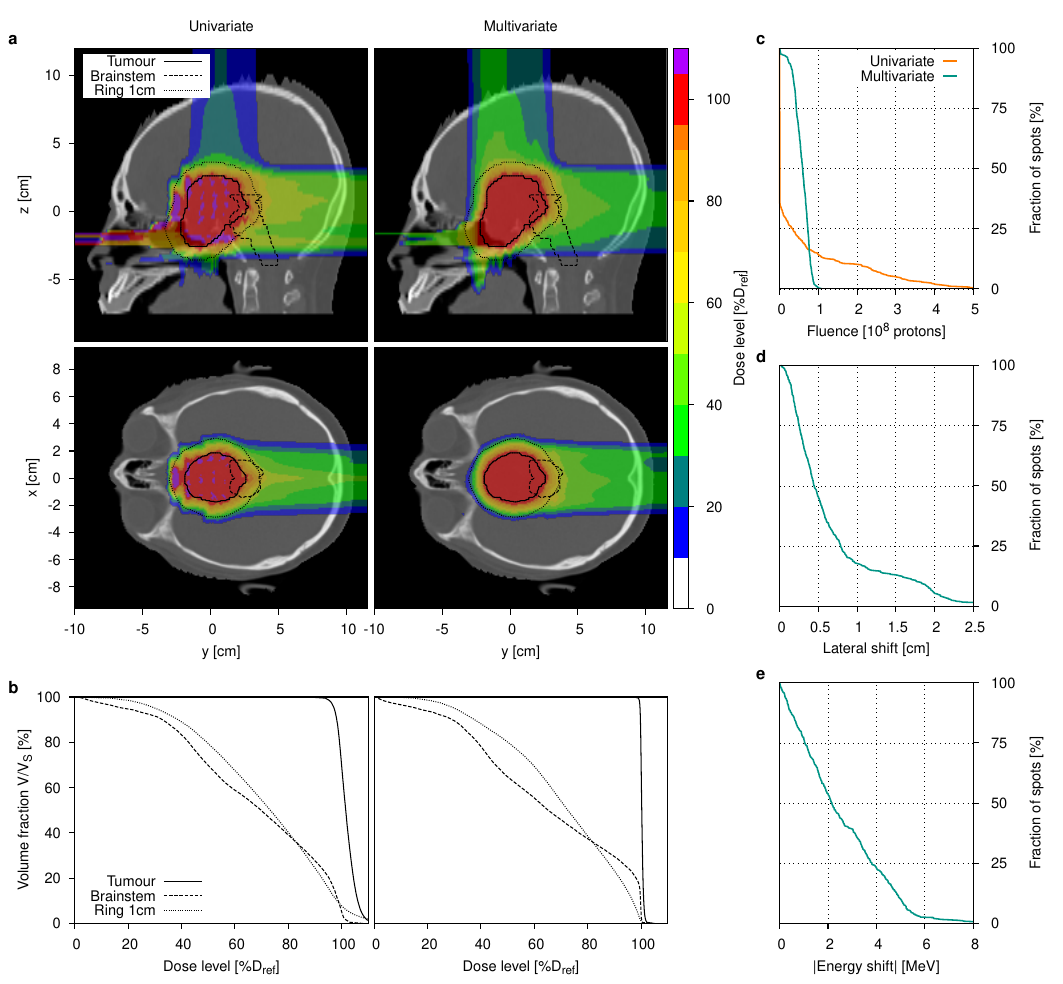}
    \caption{\textbf{Example optimizations with sparse spot placement for patient P5.} Same panels as in Fig.~\ref{fig:dosedvh}: \textbf{a}, dose slices; \textbf{b}, DVHs; \textbf{c}, spot-intensity distributions; \textbf{d--e}, lateral and energy shifts of the pencil beams after multivariate optimization.}
    \label{fig:spotreduced5}
\end{figure}
\begin{figure}
    \centering
    \includegraphics[width=\linewidth]{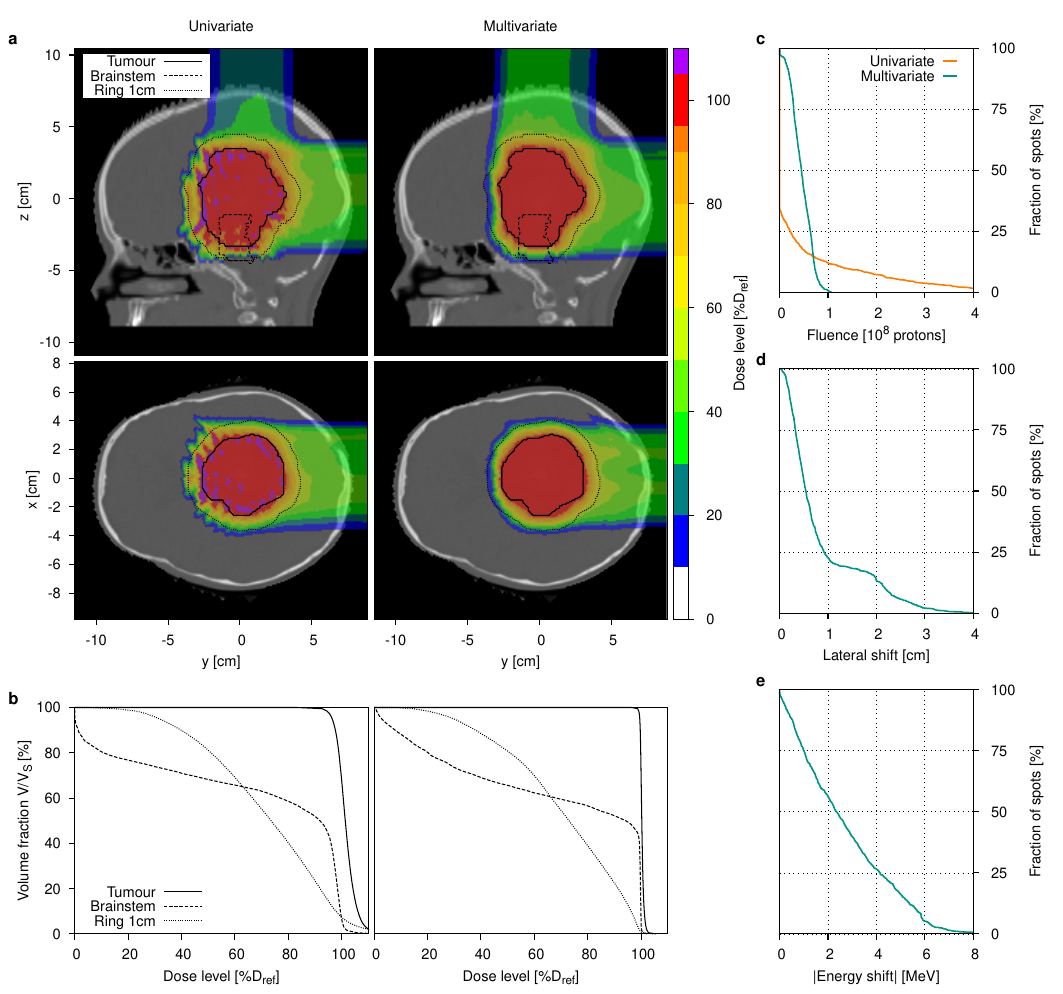}
    \caption{\textbf{Example optimizations with sparse spot placement for patient P6.} Same panels as in Fig.~\ref{fig:dosedvh}: \textbf{a}, dose slices; \textbf{b}, DVHs; \textbf{c}, spot-intensity distributions; \textbf{d--e}, lateral and energy shifts of the pencil beams after multivariate optimization.}
    \label{fig:spotreduced6}
\end{figure}
\begin{figure}
    \centering
    \includegraphics[width=\linewidth]{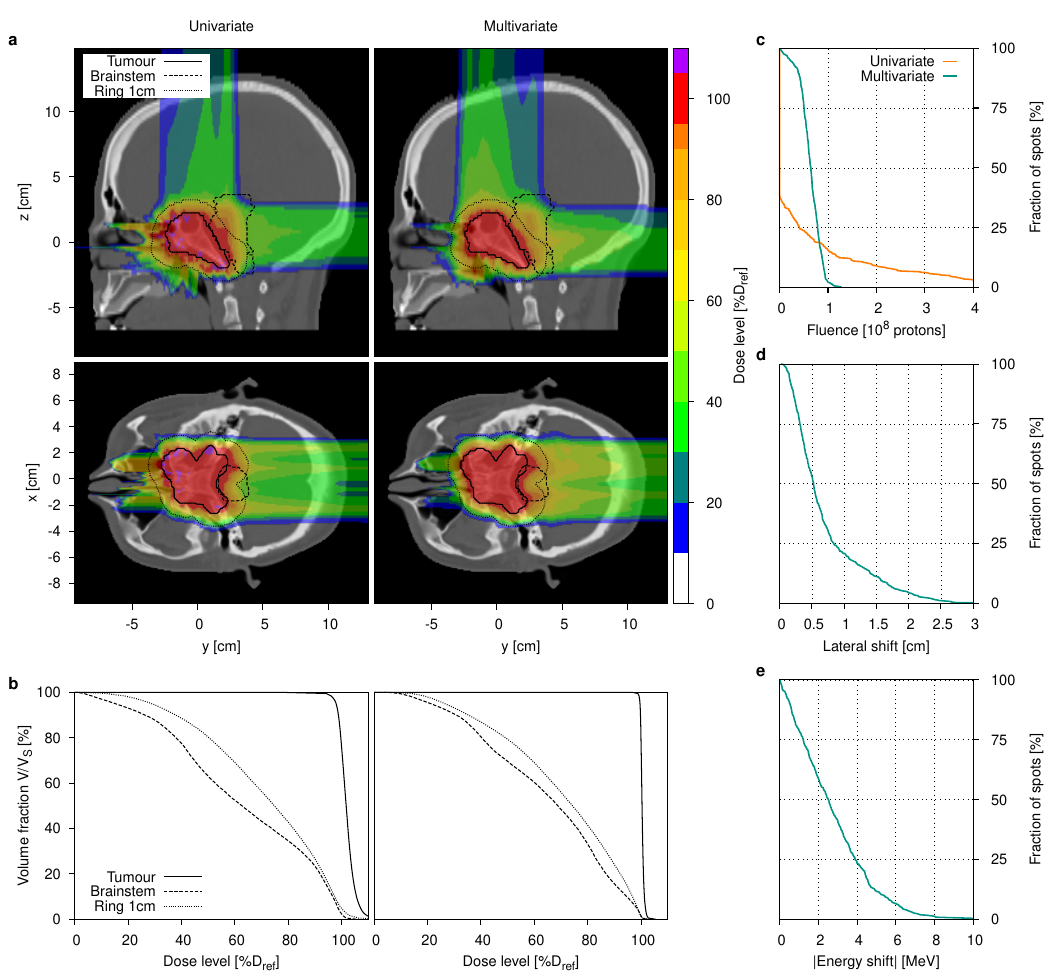}
    \caption{\textbf{Example optimizations with sparse spot placement for patient P7.} Same panels as in Fig.~\ref{fig:dosedvh}: \textbf{a}, dose slices; \textbf{b}, DVHs; \textbf{c}, spot-intensity distributions; \textbf{d--e}, lateral and energy shifts of the pencil beams after multivariate optimization.}
    \label{fig:spotreduced7}
\end{figure}
\begin{figure}
    \centering
    \includegraphics[width=\linewidth]{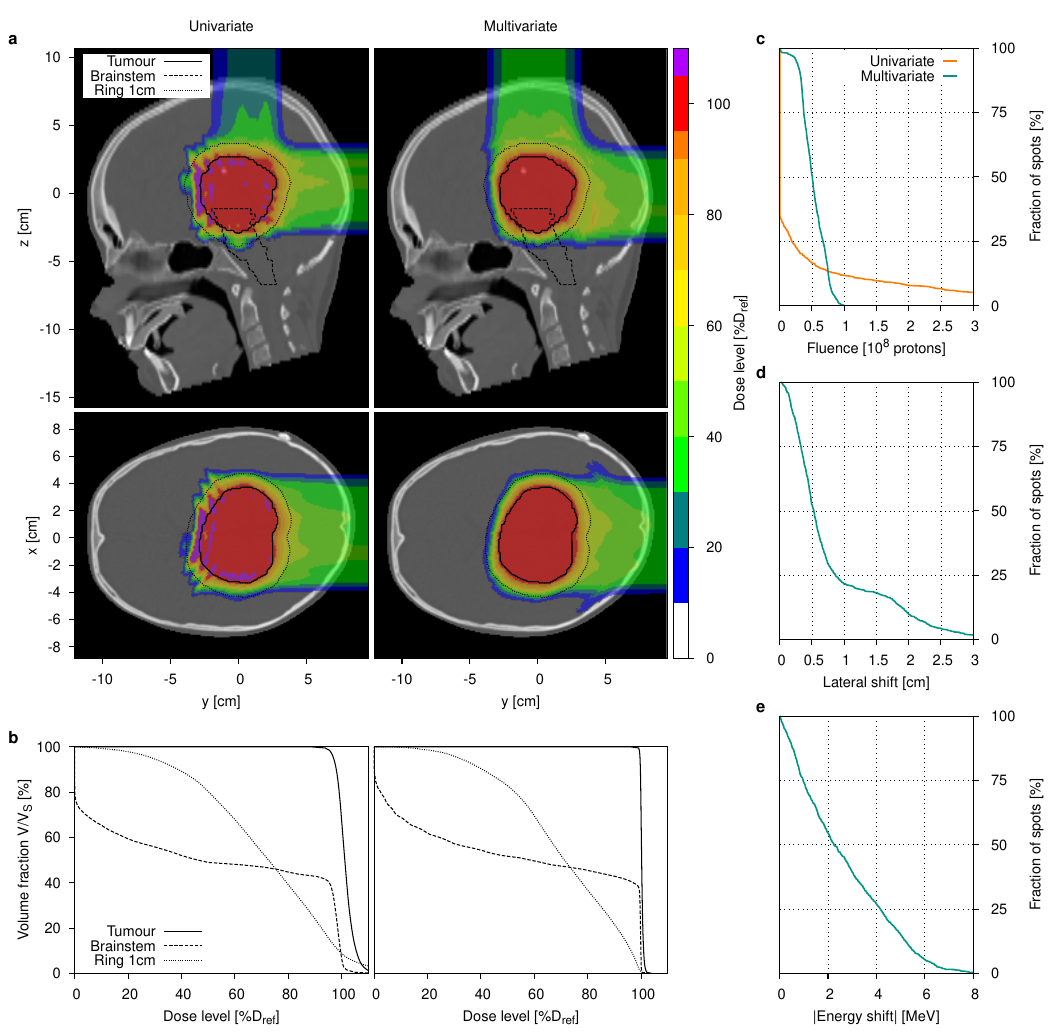}
    \caption{\textbf{Example optimizations with sparse spot placement for patient P8.} Same panels as in Fig.~\ref{fig:dosedvh}: \textbf{a}, dose slices; \textbf{b}, DVHs; \textbf{c}, spot-intensity distributions; \textbf{d--e}, lateral and energy shifts of the pencil beams after multivariate optimization.}
    \label{fig:spotreduced8}
\end{figure}
\begin{figure}
    \centering
    \includegraphics[width=\linewidth]{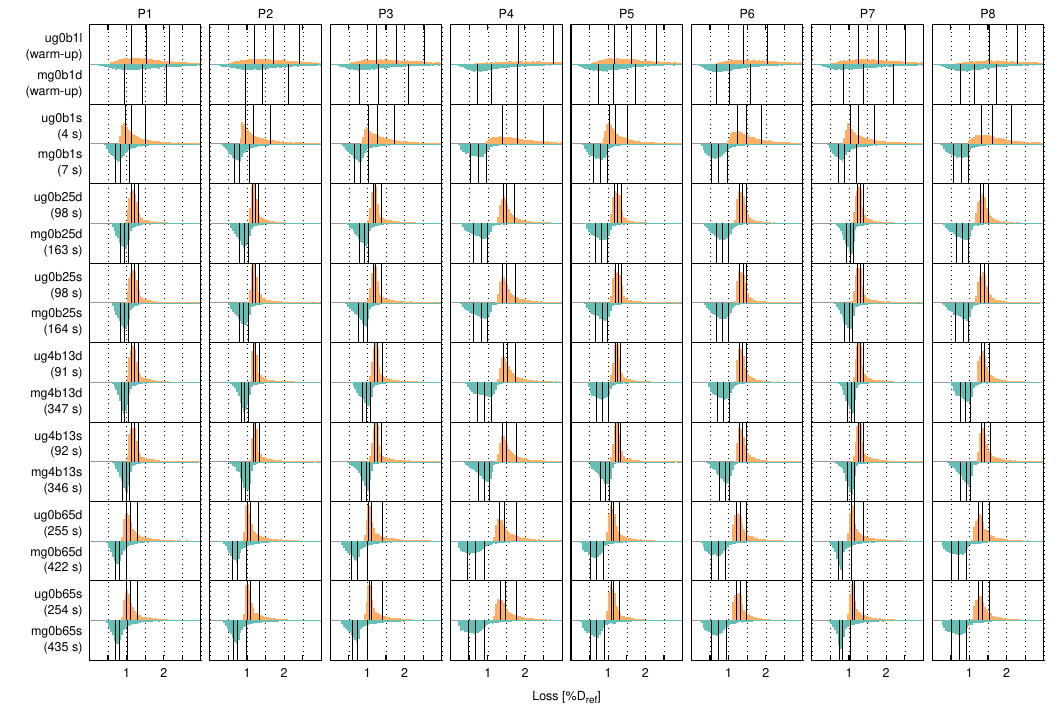}
    \caption{\textbf{Loss distributions of the robust optimization schemes for all patients.} Same configurations and evaluation as in Fig.~\ref{fig:robustness} (labels as defined in the main text), shown for patients P1--P8. Each pair of rows contrasts a univariate (orange, top) with a multivariate (teal, bottom) run; histograms are based on $10^4$ random scenarios, vertical lines mark the quartiles, and mean runtimes are given in parentheses.}
    \label{fig:violin_all}
\end{figure}
\end{document}